\documentclass[aps,twocolumn,prl,reprint,amsmath,amssymb,floatfix,footinbib,nobibnotes,superscriptaddress]{revtex4-2}
\usepackage{amsmath,amssymb,bm,graphicx,microtype,needspace}
\usepackage{xcolor}
\definecolor{bodyheadingmagenta}{RGB}{204,0,153}
\definecolor{prlrefblue}{RGB}{0,51,153}
\newcommand{\bodyheading}[1]{\textcolor{bodyheadingmagenta}{\textit{#1}}}
\usepackage{mathtools,fancyhdr,placeins,booktabs}
\usepackage{hyperref}

\graphicspath{{./}{Figures/}}

\hypersetup{colorlinks=true,citecolor=prlrefblue,urlcolor=prlrefblue,pdftitle={Quantum-Battery Readout of Spatial and Dynamical Critical Exponents}}
\newcommand{\SMFigureRef}[1]{\hyperlink{smfig:#1}{Fig.~\ref*{fig:#1}}}

\newcommand{\SMFigurePanelRef}[2]{\hyperlink{smfig:#1}{Fig.~\ref*{fig:#1}(#2)}}

\newcommand{\SMFigureGraphic}[2][0.80\linewidth]{%
  \IfFileExists{#2.pdf}{\includegraphics[width=#1]{#2.pdf}}{%
  \IfFileExists{#2.png}{\includegraphics[width=#1]{#2.png}}{%
  \IfFileExists{Figures/#2.pdf}{\includegraphics[width=#1]{Figures/#2.pdf}}{%
  \IfFileExists{Figures/#2.png}{\includegraphics[width=#1]{Figures/#2.png}}{%
  \PackageWarning{SM}{Missing graphic #2.pdf or #2.png; skipped image (no fabricated plot)}%
  }}}}%
}

\newcommand{\SMTOCMajor}[3]{%
  \par\noindent\hbox to\linewidth{%
    \hyperref[#3]{\textcolor{black}{\bfseries #1\enspace #2}}%
    \nobreak\leaders\hbox to0.60em{\hss.\hss}\hfill\nobreak
    \hyperref[#3]{\textcolor{black}{\pageref*{#3}}}}\par}
\newcommand{\SMTOCMinor}[3]{%
  \par\noindent\hbox to\linewidth{%
    \hspace*{1.7em}\hyperref[#3]{\textcolor{black}{#1\quad #2}}%
    \nobreak\leaders\hbox to0.60em{\hss.\hss}\hfill\nobreak
    \hyperref[#3]{\textcolor{black}{\pageref*{#3}}}}\par}

\makeatletter
\newenvironment{SMbibliography}[1]{%

  \def\NAT@bibsetup{\NATx@bibsetnum{#1}}%
  \begin{NAT@thebibliography}{#1}%
}{\end{NAT@thebibliography}}
\makeatother

\begin{document}

\title{Quantum-Battery Readout of Spatial and Dynamical Critical Exponents}

\author{Xuezheng Ji}
\affiliation{College of Physics, Nanjing University of Aeronautics and Astronautics, Nanjing 211106, China}

\author{Qiang Luo}
\email[Contact author: ]{qiangluo@nuaa.edu.cn}
\affiliation{College of Physics, Nanjing University of Aeronautics and Astronautics, Nanjing 211106, China}
\affiliation{Key Laboratory of Aerospace Information Materials and Physics (NUAA), MIIT, Nanjing 211106, China}
\date{\today}

\begin{abstract}
Quantum criticality strongly influences energy storage, yet how charging responses encode universal properties of the initial state remains unclear. Here, we establish a quantum-battery readout scheme for spatial and dynamical critical exponents, taking the nonconformal Dzhaparidze--Nersesyan--Pokrovsky--Talapov transition in an integrable Ising-type chain as a paradigmatic example. Although the driven transitions near the soft momentum remain gapped, occupation-induced blocking of charging channels encodes incommensurability in the first-peak displacement, temporal interference, and mean storage deficit, yielding $\bar\beta=1/2$. A thermal scaling theory further reveals that the ratio of logarithmic slopes governing thermal and finite-size peak drifts yields the dynamical exponent $z$, eliminating the microscopic field-to-energy conversion factor. We validate the dynamical readout for quadratic and quartic band edges, recovering the expected values $z=2$ and $4$. Our findings establish a route to probing equilibrium quantum criticality without directly exciting its soft modes.
\end{abstract}

\maketitle
\setlength{\abovedisplayskip}{5pt plus 1pt minus 1pt}
\setlength{\belowdisplayskip}{5pt plus 1pt minus 1pt}
\setlength{\abovedisplayshortskip}{3pt plus 1pt minus 1pt}
\setlength{\belowdisplayshortskip}{4pt plus 1pt minus 1pt}

\noindent\bodyheading{Introduction.---}
Quantum criticality manifests itself in both spatial correlations and the dynamics of low-energy excitations~\cite{Sun2026,SotoGarcia2024}. At commensurate--incommensurate transitions, the spatial (incommensurability) exponent $\bar\beta$ governs the onset of the wavevector shift, while the dynamical exponent $z$ dictates the scaling of energy with momentum. These exponents provide complementary spatial and dynamical information, particularly at nonconformal quantum critical points. Their determination conventionally relies on spatial correlations~\cite{Fitouchi2026,Zhang2025a}, excitation spectra~\cite{Samajdar2018,Campostrini2014,Blosser2018,Radaelli2026,Sun2026}, or driven critical dynamics~\cite{Keesling2019,Zhang2025b,Wang2025,SotoGarcia2024,Wei2019}. Resolving the growing modulation length and vanishing energy scale near criticality is challenging, motivating a readout of both exponents from a single nonequilibrium observable.

Quantum batteries provide a promising setting for such a readout~\cite{Campaioli2024,Ferraro2026,Cruz2022}. Previous studies have focused on improving charging performance~\cite{Mondal2022,Pavone2026,Romero2026}, exploiting quantum criticality to enhance energy storage or extractable work~\cite{Barra2022,Abah2022,Grazi2024,Kheiri2026}, protecting stored energy against losses~\cite{Catalano2024,Song2024,Song2025}, and identifying critical signatures in charging responses and work statistics~\cite{Grazi2025a,Grazi2025b,Liu2026,GomezRuiz2025}. Meanwhile, quench dynamics probes equilibrium quantum criticality~\cite{Titum2019,Wei2026,Yu2023,Zou2023}. Rather than exploiting criticality to improve battery performance, we use energy storage to probe the critical properties of the initial state, even when the driven transitions remain gapped. Crucially, initial-state occupations determine which charging channels are available.

A commensurate--incommensurate transition offers a natural setting for testing this idea: its emerging modulation length $2\pi/Q$ is set by the wavevector shift $Q$~\cite{Orignac2016,Zhang2025a}. The Dzhaparidze--Nersesyan--Pokrovsky--Talapov (DN--PT) transition is a paradigmatic example of nonconformal criticality associated with the proliferation of dilute solitons with quadratic dispersion~\cite{Dzhaparidze1978,Pokrovsky1979}. The square-root onset of $Q$ and the quadratic band edge fix $\bar\beta=1/2$ and $z=2$, respectively~\cite{Schulz1980,Chitra1997}. This universality class arises in field-driven and frustrated spin chains, bosonic flux ladders, and Rydberg arrays~\cite{Chitra1997,Fitouchi2026,Orignac2016,Chepiga2021}.

Here, we establish the DN--PT character of a field-driven transition in an integrable Ising chain with Dzyaloshinskii--Moriya interaction~\cite{Antal1997,Luo2022} and develop charging-based probes of nonconformal quantum criticality. The soft modes of the initial Hamiltonian become gapless, yet the transitions driven by the charging field retain a finite energy gap near the critical momentum. Instead, the emerging momentum pocket blocks charging channels, allowing temporal charging signatures to reveal spatial criticality. Thermal occupations and finite-size quantization further yield a logarithmic slope ratio that directly measures the dynamical exponent. We establish the underlying storage scaling theory and extend the dynamical readout from the quadratic DN--PT edge to a quartic edge in an extended XY chain.

\noindent\bodyheading{Identification of DN--PT criticality.---}
We consider the $N$-spin Ising chain with Dzyaloshinskii--Moriya interaction,
\begin{equation}\label{eq:model}
\mathcal H(h)=-\sum_{j=1}^{N}\bigl[J\sigma_j^x\sigma_{j+1}^x+h\sigma_j^z+\tfrac D2\kappa_j\bigr],
\end{equation}
where $\kappa_j=\sigma_j^x\sigma_{j+1}^y-\sigma_j^y\sigma_{j+1}^x$, $\sigma_j^\alpha$ are Pauli matrices, and $J$, $D$, and $h$ denote the exchange, chiral coupling, and transverse field. For periodic boundaries and $J=\hbar=1$, the signed dispersion \mbox{$\varepsilon_k=2\sqrt{1+h^2-2h\cos k}+2D\sin k$} follows from Jordan--Wigner fermionization~\cite{Lieb1961,Pfeuty1970}. Its odd-in-$k$ shift permits a negative-energy pocket while the Bogoliubov energy scale remains finite.

\begin{figure*}[t]
\centering
\includegraphics[width=0.98\textwidth]{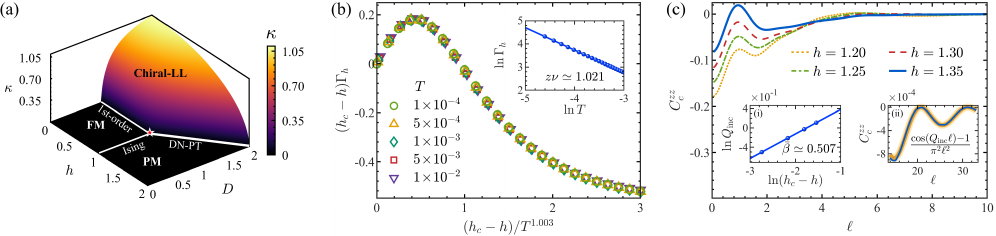}
\caption{Independent benchmarks of DN--PT criticality. (a) Ground-state chirality $\kappa$ in the $D$--$h$ plane, with the multicritical point $(1,1)$ (star) and DN--PT boundary $h_c=D>1$. (b) Magnetic Gr\"uneisen scaling at $D=\sqrt2$: collapse of $(h_c-h)\Gamma_h$ versus $(h_c-h)/T^\lambda$ gives $\lambda\simeq1.003$; the inset yields $z\nu\simeq1.021$ at $h_c$ ($0.012\le T\le0.022$). (c) Connected correlations $C_c^{zz}(\ell)$ at $D=\sqrt2$. Insets: fit of $Q_{\rm inc}=Q$ ($\bar\beta\simeq0.507$, $35\le\ell\le240$) and comparison with Eq.~\eqref{eq:czz} at $h=1.35$.}
\label{fig:chirality}
\end{figure*}

Figure~\ref{fig:chirality}(a) maps the ferromagnetic, paramagnetic, and chiral Luttinger liquid (LL) phases~\cite{Luo2022}. For $D>1$, set $\varrho=\sqrt{D^2-1}$. Expanding about $h_c=D$ and $k_c=-\arctan\varrho$ gives $\varepsilon_k\simeq(2\varrho/D)(h-h_c)+\varrho(k-k_c)^2$, hence $z=2$ from $\varepsilon_k(h_c)\propto|k-k_c|^z$. Two Fermi points merge at this quadratic edge, distinguishing it from the linear Ising transition~\cite{Gao2025}. The anisotropic XY extension retains the edge away from the multicritical point (Supplemental Material [SM], Sec.~S1.A~\cite{SM}).

An independent thermodynamic benchmark is provided by the magnetic Gr\"uneisen ratio $\Gamma_h=(\partial T/\partial h)_S/T$~\cite{Zhu2003,Garst2005,Breunig2017,Zhang2019,Ding2021,Luo2022,Zhao2026}. At $h_c$, $\Gamma_h\sim T^{-1/(z\nu)}$. In Fig.~\ref{fig:chirality}(b), the collapse of $(h_c-h)\Gamma_h$ against $(h_c-h)/T^\lambda$ with $\lambda=1/(z\nu)$ gives $\lambda\simeq1.003$, while the critical-field fit (inset) yields $z\nu\simeq1.021$. Both agree with the analytical result $z\nu=1$ [Eq.~\eqref{eq:grscaling}], implying $\nu=1/2$ for the quadratic edge. Appendix~A details the Gr\"uneisen scaling and the distinct multicritical endpoint, which is excluded from the isolated-edge readout below.

The bond chirality $\kappa=\langle\kappa_j\rangle=-2\partial_De_0$ ($e_0$ is the ground-state energy density) is nonzero only in the chiral LL phase [Fig.~\ref{fig:chirality}(a)], vanishing as $(h_c-h)^{1/2}$ at the DN--PT boundary. For $C_c^{zz}(r)=\langle\sigma_j^z\sigma_{j+r}^z\rangle-\langle\sigma_j^z\rangle\langle\sigma_{j+r}^z\rangle$, Green functions and Wick contractions~\cite{Lieb1961,Barouch1971} yield
\begin{equation}\label{eq:czz}
C_c^{zz}(r)\simeq-\frac{2\varrho^2}{\pi^2D^2}\frac{1-\cos(Qr)}{r^2},
\end{equation}
where $Q=2\arccos(h/h_c)\simeq2\sqrt{2/h_c}(h_c-h)^{1/2}$ for $1<h<h_c$. Here $Q=k_2-k_1$ is the Fermi-point separation (SM, Sec.~S1.C~\cite{SM}), with the long-distance limit taken before pocket closure. The wavevector fits in Fig.~\ref{fig:chirality}(c) yield $\bar\beta\simeq0.507$, consistent with $1/2$. Thus the quadratic dispersion, thermodynamic scaling, and wavevector onset establish $z=2$, $z\nu=1$, and $\bar\beta=1/2$, respectively, as independent benchmarks for the charging readout.

\begin{figure*}[t]
\centering
\includegraphics[width=0.98\textwidth]{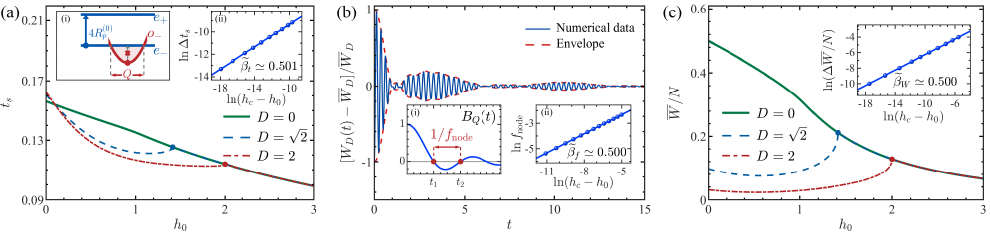}
\caption{Spatial scaling of energy storage at $T=0$ and $h_1=5$ in the thermodynamic limit. (a) First-peak time $t_s$ for $D=0,\sqrt2,2$; insets show (i) parity-selective charging and occupation-induced blocking within a momentum pocket of width $Q$ and (ii) the shift exponent $\widetilde\beta_t\simeq0.501$. (b) Normalized oscillations ($D=\sqrt2$, $h_0=1.4$) and the modulus of the normalized complex amplitude (dashed); insets show (i) the demodulated pocket signal $B_Q(t)$ with its first two positive zeros and (ii) the node-frequency exponent $\widetilde\beta_f\simeq0.500$. (c) Mean storage per spin for $D=0,\sqrt2,2$, with deficit exponent $\widetilde\beta_W\simeq0.500$ (inset). Exponent fits use $D=\sqrt2$ relative to $D=0$, over $10^{-8}\le h_c-h_0\le10^{-4}$ in (a,c) and $10^{-5}\le h_c-h_0\le10^{-2}$ in (b).}
\label{fig:storage}
\end{figure*}

\noindent\bodyheading{Extracting the spatial exponent $\bar\beta$.---}
The charging pulse resolves the opening pocket through the modes that cease to absorb energy. The double quench $h(t)=h_0+h_1\Theta(t)\Theta(\tau-t)$~\cite{Grazi2024} evolves the ground state of $\mathcal H_A=\mathcal H(h_0)$, with energy $E_0$, under $\mathcal H_B=\mathcal H(h_0+h_1)$ before returning to $h_0$. The stored energy is $W(t)=\langle\mathcal H_A\rangle_t-E_0$. We use $h_1=5$ for the Ising chain throughout.

Parity conservation selects the active channels. In each $(k,-k)$ block~\cite{Lieb1961,Pfeuty1970,Luo2018}, the pulse couples the even-parity states with initial energies $\pm2R_k^{(0)}$, while odd states containing one fermion have energies $\pm2D\sin k$. At the pocket boundary $R_k^{(0)}=D\sin k$, the lower even and odd levels cross while the even-sector spacing $4R_k^{(0)}$ stays finite. The left inset of Fig.~\ref{fig:storage}(a) illustrates this crossing using the lower even level as the energy reference ($p=k>0$). The odd ground state inside the pocket cannot absorb energy from the pulse, so each newly occupied momentum removes a charging channel. The Dzyaloshinskii--Moriya term changes these occupations without changing the even-sector matrix elements or frequencies~\cite{Wang2018}. Block evolution gives~\cite{Grazi2024}
\begin{equation}\label{eq:timework}
\frac{W(t)}N=\int_0^\pi\!\frac{dk}{2\pi}K_kF_{0,k}
\bigl[1-\cos(4R_k^{(1)}t)\bigr],
\end{equation}
where $R_k^{(\upsilon)}=\sqrt{(h_0+\upsilon h_1-\cos k)^2+\sin^2k}$ is the Bogoliubov energy scale, with $\upsilon=0,1$ labeling the initial and charging Hamiltonians, respectively. The smooth kernel $K_k=2h_1^2\sin^2k/(R_k^{(0)}[R_k^{(1)}]^2)$ weights each channel, and $F_{0,k}=\Theta(R_k^{(0)}-D\sin k)$ selects the active pairs. Positive $k$ labels a pair, so the closing pocket enters the even kernel at $|k_c|$.

The $D=0$ reference has the same charging kernel and frequency, so subtracting its charging trace isolates the blocked pocket of width $Q$. Write $w_D(t)=W_D(t)/N$, and let $K_c$ denote the smooth, nonzero charging weight at pocket closure. The resulting deficit encodes spatial criticality in three complementary ways.

A finite-time readout is provided by the displacement of the first charging peak. At fixed $t$, integration of Eq.~\eqref{eq:timework} over the blocked pocket gives $w_0(t)-w_D(t)=K_cQ[1-\cos(\Omega_ct)]/(2\pi)+\mathcal{O}(Q^3)$, where $w_0(t)$ is the reference trace and $\Omega_c=4R_{|k_c|}^{(1)}$ at closure. Let $\Delta t_s=t_s^{(0)}-t_s^{(D)}$ denote the first-peak displacement relative to the reference at the same $h_0$. Expanding the peak condition about the reference maximum yields
\begin{equation}\label{eq:peakshift}
\Delta t_s=\frac{K_c\Omega_c\sin(\Omega_ct_c)}{2\pi\mathcal C}\,Q+\mathcal{O}(Q^2),
\end{equation}
where $t_c$ is the common isolated peak time at criticality and $\mathcal C=-w_0''(t_c)>0$ (SM, Sec.~S2.B~\cite{SM}). For a nonvanishing linear coefficient, $|\Delta t_s|\propto(h_c-h_0)^{\bar\beta}$, yielding $\widetilde\beta_t\simeq0.501$ in Fig.~\ref{fig:storage}(a). The peak time remains finite at criticality, although the vanishing displacement requires sufficient time resolution.

Temporal interference probes the frequency structure of the blocked channels. Their charging frequencies $\Omega(k)=4R_k^{(1)}$ span a bandwidth $\Delta\Omega\simeq|v_c|Q$. Demodulating the reference-subtracted oscillatory deficit at the mean endpoint frequency yields the normalized in-phase pocket signal $B_Q(t)$, distinct from the full-storage envelope (SM, Sec.~S2.C~\cite{SM}). It approaches $\sin\theta/\theta$ for fixed $\theta=|v_c|Qt/2$ as $Q\to0$. Let $t_1<t_2$ be its first two positive zeros [Fig.~\ref{fig:storage}(b), left inset]. Their inverse spacing, $f_{\mathrm{node}}=1/(t_2-t_1)$, obeys
\begin{equation}\label{eq:nodefrequency}
f_{\mathrm{node}}=\frac{|v_c|}{2\pi}Q+\mathcal{O}(Q^3),
\end{equation}
where $v_c=\partial_k\Omega|_{k=|k_c|,\,h_0=h_c}\ne0$ is the slope of the charging spectrum. The node spacing grows as $Q^{-1}$, unlike the finite first-peak time. Although a frequency, $f_{\mathrm{node}}$ measures the spatial rather than the dynamical exponent, as confirmed by $\widetilde\beta_f\simeq0.500$ in Fig.~\ref{fig:storage}(b).

Finally, time averaging isolates the total weight of the blocked channels. The mean storage deficit $\Delta\overline W\equiv\overline W_0-\overline W_D$ obeys
\begin{equation}\label{eq:deficit}
\frac{\Delta\overline W}{N}=\frac{K_c}{2\pi}Q+\mathcal{O}(Q^3).
\end{equation}
The fit $\widetilde\beta_W\simeq0.500$ [Fig.~\ref{fig:storage}(c)] recovers $\bar\beta=1/2$ without calibrating $K_c$, which is needed only to infer the absolute value of $Q$. This integrated readout connects spatial and dynamical criticality: at zero temperature the deficit measures the occupied pocket, whereas at finite temperature it probes the thermal occupation window.

\noindent\bodyheading{Extracting the dynamical exponent $z$.---}
We now vary the initial temperature while keeping the charging pulse fixed. For an initial Gibbs state $\rho_A=e^{-\beta\mathcal H_A}/Z_A$ with inverse temperature $\beta=1/T$ ($k_B=1$), Eq.~\eqref{eq:timework} holds in the thermodynamic limit with $F_{\beta,k}=1-n_F(\varepsilon_{-,k})-n_F(\varepsilon_{+,k})$ replacing $F_{0,k}$ (SM, Sec.~S3.A~\cite{SM}); here $\varepsilon_{\pm,k}=2(R_k^{(0)}\pm D\sin k)$ and $n_F(E)=(e^{\beta E}+1)^{-1}$. Charging remains isolated and storage is measured relative to the initial thermal energy. Thermal occupations reactivate blocked channels in the chiral LL and suppress paramagnetic charging.

Let $\Delta\overline w_\beta$ be the reference-subtracted mean storage per spin, with the odd-in-$k$ dispersion term switched off in the reference. For an isolated one-dimensional soft edge $\varepsilon(q)\simeq c|q|^z+u\Delta h$, $c,u>0$, the signed detuning $\Delta h$ is positive on the gapped side. With $x=u\Delta h/T$ and a smooth charging kernel ($K_c\ne0$), the initial thermal occupation window yields the singular deficit
\begin{equation}\label{eq:criticalstorage}
\Delta\overline w_{\rm s}\simeq\frac{K_c}{2\pi}\int_{-\infty}^{\infty}\!\frac{dq}{1+e^{c|q|^z/T+x}}=T^{1/z}\mathcal F_z(x),
\end{equation}
where the scaling function in these free-fermion models is
\begin{equation}\label{eq:scalefunction}
\mathcal F_z(x)=-\frac{K_c\Gamma(1+1/z)}{\pi c^{1/z}}
\operatorname{Li}_{1/z}(-e^{-x}),
\end{equation}
where $\operatorname{Li}_s$ is the polylogarithm. The singular contribution arises from real-momentum occupations, not from a direct resonance with the critical excitation. For the quadratic DN--PT edge, $c=\varrho$ and $u=2\varrho/D$. The nearest complex-momentum poles give the thermal wavevector $Q_T=2\sqrt{T/\varrho}\operatorname{Re}\sqrt{-x+i\pi}$. Equation~\eqref{eq:criticalstorage} yields
\begin{equation}\label{eq:thermaldeficit}
\Delta\overline w_{\rm s}\simeq\frac{K_c}{2\pi}Q_T\mathcal R(x),
\end{equation}
where $\mathcal R(x)=-\sqrt\pi\operatorname{Li}_{1/2}(-e^{-x})/[2\operatorname{Re}\sqrt{-x+i\pi}]$. On the chiral LL side, $\mathcal R(x)\to1$ and $Q_T\to Q$ to leading band-edge order as $T\to0$ ($x\to-\infty$), recovering Eq.~\eqref{eq:deficit} (SM, Sec.~S3.A~\cite{SM}).

To test the scaling theory beyond DN--PT, we consider an extended XY chain with Dzyaloshinskii--Moriya and three-site interactions~\cite{Gottlieb1999,Krokhmalskii2008,Cao2024}. At $(D,F,\gamma,h_c)=(2/5,4/5,1/5,-4/5)$, an isolated quartic edge at $k_c=\pi/3$ has $c=3\sqrt3/10$, $u=\sqrt3/2$, and $\Delta h=h_c-h_0$ (SM, Sec.~S4~\cite{SM}). For a pulse $\Delta h_{\rm ch}=0.7$, the charging weight and opposing regular slope are nonzero.

\begin{figure}[t]
\centering
\includegraphics[width=0.95\linewidth]{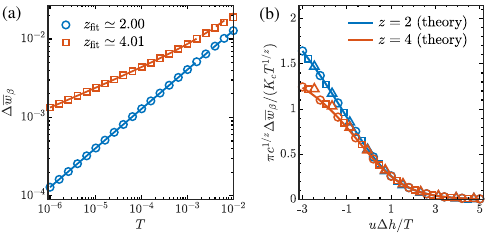}
\caption{{ Thermal scaling of the reference-subtracted storage deficit for quadratic ($z=2$, $D=\sqrt2$, $h_1=5$) and quartic ($z=4$, extended XY chain) edges. (a) Critical-field deficit: correction-aware fits over $10^{-6}\le T\le10^{-3}$ give $z\simeq2.00$ and $4.01$; dashed lines extrapolate the fits. (b) Normalized deficit versus $x=u\Delta h/T$; circles, squares, and triangles denote $T=10^{-4},10^{-3},10^{-2}$ ($z=2$) and $10^{-6},10^{-5},10^{-4}$ ($z=4$). Lines: Eq.~\eqref{eq:scalefunction} without metric prefactors.}}
\label{fig:thermalscaling}
\end{figure}

{ At $h_0=h_c$, fits of $\ln\Delta\overline w=C+z_{\rm fit}^{-1}\ln T+aT^{2/z_{\rm fit}}$ yield $z_{\rm fit}\simeq2.00$ and $4.01$ [Fig.~\ref{fig:thermalscaling}(a); SM, Secs.~S3.A and S4.D~\cite{SM}].} After removing the metric factors $K_c$ and $c$, the data approach the corresponding scaling functions [Fig.~\ref{fig:thermalscaling}(b)]. Beyond the direct power-law readout, the same scaling theory governs the drift of the storage maximum on the gapped side. Combining its thermal and finite-size scaling yields $z$ without isolating the singular storage deficit or calibrating the field-to-energy conversion factor.

\begin{figure}[t]
\centering
\includegraphics[width=0.95\linewidth]{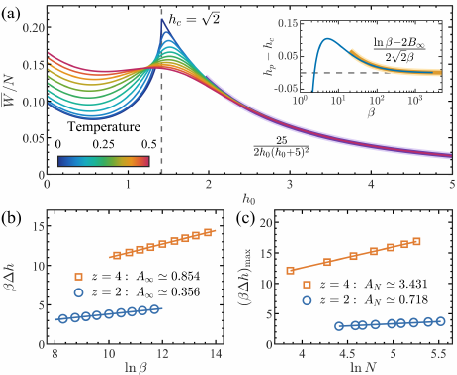}
\caption{Thermal and finite-size scaling of the storage-peak drift. (a) Mean storage per spin at $D=\sqrt2$, $h_1=5$, and $0\le T\le0.5$; the purple line is the high-field asymptote, and the inset compares the peak shift with its low-temperature asymptote. (b) Thermodynamic-limit $\beta\Delta h$ and (c) its maximum over temperature at finite $N$, for $z=2$ (circles) and $z=4$ (squares). The shift is positive towards the gapped side. Symbols: selected numerical data; lines: fits (SM, Secs.~S3 and S4). { Slope ratios give $z_{\rm QB}\simeq2.02$ and $4.02$, respectively.}}
\label{fig:dynamical}
\end{figure}

As the gap increases on the gapped side, thermally occupied states that block charging become depleted and charging weight is restored, whereas the regular storage background decreases with detuning into this phase. Their slopes balance at the storage maximum, illustrated for the quadratic edge in Fig.~\ref{fig:dynamical}(a).

In the activated regime $u\Delta h/T\gg1$, Eq.~\eqref{eq:criticalstorage} gives a gapped-side deficit proportional to $T^{1/z}e^{-u\Delta h/T}$. A field derivative supplies $1/T$, yielding $\beta^{1-1/z}e^{-\beta u\Delta h}$. For $z>1$, balancing it against the opposing regular slope $\Lambda_{\rm bg}=-\partial_{\Delta h}\overline w_{\rm reg}|_{\Delta h=0,T=0}>0$ gives
\begin{equation}\label{eq:thermaldrift}
\beta\Delta h_\beta=A_\infty\ln\beta+B_T+o(1),
\end{equation}
with $\Delta h_\beta=|h_p-h_c|$ on the gapped side and $A_\infty=(1-1/z)/u$. The offset $B_T$ is protocol dependent, and the remainder vanishes as $\beta\to\infty$. Figure~\ref{fig:dynamical}(a) compares the quadratic-edge shift with its low-temperature asymptote (Appendix~B), while Fig.~\ref{fig:dynamical}(b) verifies the logarithmic drift for both edges. The fits require a known or independently determined $h_c$, since an error $\delta h_c$ is amplified by $\beta$ in the rescaled shift.

Finite size provides the independent scaling needed to eliminate this conversion~\cite{Campostrini2014}. For a nonresonant sequence with an infrared gap of order $N^{-z}$, each soft level has weight $1/N$. Optimizing the activated field response over temperature selects $\beta\sim N^z$, producing a prefactor of order $N^{z-1}$.

For the quadratic edge, we combine the even-antiperiodic and odd-periodic fermion sectors of periodic spins with their parity-projected Gibbs weights, including unpaired modes. The sequence $N=8m+2$ ($m\in\mathbb{N}$) avoids an exact zero mode in either grid. For the quartic edge, we use a fixed antiperiodic fermionic ensemble with $N=24m$ and a nonzero momentum offset (SM, Sec.~S4~\cite{SM}). Independent temperature optimization at each size gives
\begin{equation}\label{eq:finitedrift}
(\beta\Delta h_{\beta,N})_{\max}=A_N\ln N+\mathcal{O}(1),
\end{equation}
where $A_N=(z-1)/u$. With the same leading field-to-energy factor in the continuum and finite-size responses, their ratio gives
\begin{equation}\label{eq:emratio}
z_{\rm QB}\equiv\frac{A_N}{A_\infty}=z.
\end{equation}
Two individually nonuniversal slopes thus yield a universal exponent without calibrating $u$. Independent fits in Fig.~\ref{fig:dynamical}(b,c) give { $z_{\rm QB}\simeq2.02$ and $4.02$ for the quadratic and quartic edges, respectively}, corroborating the thermal readout in Fig.~\ref{fig:thermalscaling}. No temperature--size relation is imposed during optimization. The fitting windows and convergence tests are given in SM, Secs.~S3.B, S3.C, and S4~\cite{SM}.

The two benchmarks support the general scaling theory for dynamical readout at isolated soft band edges with $z>1$ (Appendix~B). For a linearly detuned edge, the pocket width $Q\simeq2(-u\Delta h/c)^{1/z}$ on the gapless side implies $\bar\beta=1/z$, giving $\bar\beta=1/2$ and $1/4$ for the quadratic and quartic edges, respectively. The quartic value is independently recovered from the zero-temperature storage deficit ($\bar\beta\simeq0.250$; SM, Sec.~S4.C~\cite{SM}). Although $\bar\beta$ and $z$ are related for these edges, the spatial and dynamical readouts probe distinct aspects of criticality without assuming this relation.

\noindent\bodyheading{Summary and outlook.---}
In this work, we have developed a method for extracting critical exponents from energy storage in exactly solvable spin chains. At the DN--PT transition, the emerging incommensurate pocket replaces charging-active even-parity states with odd-parity states inert to the pulse, although driven transitions near the critical momentum remain gapped. The first-peak shift, interference-node frequency, and mean storage deficit all recover the square-root onset of incommensurability ($\bar\beta=1/2$). Thermal scaling of the deficit and the ratio of nonuniversal peak-drift slopes independently recover $z=2$, the latter eliminating the need for field-to-energy calibration. Together with the Gr\"uneisen result $z\nu=1$, this gives $\nu\simeq1/2$. Both dynamical readouts also recover $z=4$ at a quartic edge, extending the approach beyond DN--PT criticality.

For the transverse-field protocol, global magnetization provides direct access to the stored energy: conservation of $\langle\mathcal H_B\rangle$ during the pulse gives $W(t)=h_1[\langle M_z(t)\rangle-\langle M_z(0)\rangle]$, with $M_z=\sum_j\sigma_j^z$. This connection is relevant to nuclear-spin batteries, where stored energy has been inferred from polarization~\cite{Joshi2022}, and to superconducting circuits supporting charging measurements~\cite{Hu2026} and engineered chiral exchange~\cite{Wang2019}. Related spin interactions have also been proposed for Rydberg arrays~\cite{Kunimi2024}. An intriguing direction is to test whether this occupation-based mechanism survives mode mixing beyond integrability~\cite{Haldar2021,Alhambra2021}. More broadly, our findings suggest that quantum criticality can be revealed not only by the excitations a drive creates, but also by the transitions that the initial state blocks.

\noindent\bodyheading{Acknowledgments.---}
Q.L. acknowledges support from the National Natural Science Foundation of China (Grants No. 12674185 and No. 12304176) and the Beijing National Laboratory for Condensed Matter Physics (Grant No. 2025BNLCMPKF022). X.J. acknowledges support from the Undergraduate Innovation and Entrepreneurship Training Program (Project No. 202610287101Z). The computations are partially supported by the High Performance Computing Platform of Nanjing University of Aeronautics and Astronautics (NUAA).

\noindent\bodyheading{Data availability.---}
The data that support the findings of this article are openly available~\cite{Ji2026}.

\onecolumngrid
\vspace{\baselineskip}
\begin{center}
\textbf{End Matter}
\end{center}

\twocolumngrid
\setcounter{equation}{0}
\renewcommand{\theequation}{A\arabic{equation}}
\renewcommand{\theHequation}{EM.A.\arabic{equation}}
\noindent\bodyheading{Appendix A: Magnetic Gr\"uneisen scaling at the DN--PT boundary and its multicritical endpoint.---}
Magnetocaloric measurements probe field-driven criticality in spin chains~\cite{Breunig2017}. Our thermodynamic test uses the magnetic Gr\"uneisen ratio~\cite{Zhu2003,Garst2005,Zhang2019,Ding2021,Luo2022,Zhao2026}, defined as $\Gamma_h=(\partial T/\partial h)_S/T=-(\partial S/\partial h)_T/C_h$, where $S$ is the entropy per spin and $C_h=T(\partial S/\partial T)_h$ is the specific heat per spin at fixed field. \mbox{At $h_c$, the leading low-temperature term is}
\begin{equation}\label{eq:grscaling}
\Gamma_h(T,h_c)\simeq-\frac{4\sqrt2\varrho}{3D}
\frac{\zeta(1/2)}{\zeta(3/2)}T^{-1}.
\end{equation}
The divergence $T^{-1/(z\nu)}$ gives $z\nu=1$, consistent with both the data collapse and the critical-field fit in Fig.~\ref{fig:chirality}(b). SM, Sec.~S1.B~\cite{SM}, derives the crossover function and its relation to the Dzyaloshinskii--Moriya response $\Gamma_D$.

At the multicritical point $(D_m,h_m)=(1,1)$, the branches $\varepsilon_{k>0}\simeq4k$ and $\varepsilon_{k<0}\simeq|k|^3/4$ instead have $z_+=1$ and $z_-=3$. Cancellation of the linear term produces an unusual, exactly solvable cubic branch coexisting with a linear one. The cubic branch dominates the low-temperature thermodynamics: $C_h\sim B_3T^{1/3}$ and $\Gamma_h\sim A_3T^{-2/3}$, with positive coefficients derived in SM, Sec.~S1.D~\cite{SM}. Its field derivative vanishes linearly in momentum at the endpoint, accounting for the distinct Gr\"uneisen scaling there.

For comparison, a holographic critical point exhibits the same $z=3$ and Gr\"uneisen power $T^{-2/3}$~\cite{Zhao2026}. This agreement concerns the indicated exponents, not an identification of the two universality classes. In our lattice model the slow cubic branch coexists with a linear branch and its field coupling is momentum dependent. The endpoint is thus distinct from the isolated quadratic edge at $D>1$ considered in the main-text battery readout.

\setcounter{equation}{0}
\renewcommand{\theequation}{B\arabic{equation}}
\renewcommand{\theHequation}{EM.B.\arabic{equation}}

\noindent\bodyheading{Appendix B: Dynamical exponent from peak drift.---}
For the isolated soft edge of Eq.~\eqref{eq:criticalstorage} with a smooth, nonzero charging weight $K_c$, let $D_h$ be the magnitude of the singular field derivative of the storage density. For $\beta u\Delta h\gg1$, the continuum momentum integral supplies $\beta^{-1/z}$ and the field derivative supplies $\beta u$, giving
\begin{equation}\label{eq:emslopes}
D_h^{(\infty)}\propto\beta^{1-1/z}e^{-\beta u\Delta h}.
\end{equation}
Balancing this against $\Lambda_{\rm bg}>0$ gives $A_\infty=(1-1/z)/u$ for $z>1$. At $D=\sqrt2$, $\Delta h_\beta\simeq(\ln\beta-2B_\infty)/(2\sqrt2\beta)$, with $B_\infty=\ln[2\sqrt{\pi\varrho}\Lambda_{\rm bg}/(uK_c)]$ [Fig.~\ref{fig:dynamical}(a); SM, Sec.~S3.B~\cite{SM}].

On a nonresonant grid with fixed fractional momentum offset, each mode has weight $1/N$ and the lowest soft energy scales as $N^{-z}$. Let $\alpha=\beta/N^z$ and $S(\alpha)$ be the sum of the soft-mode Boltzmann weights. Then
\begin{equation}\label{eq:emsize}
D_h^{(N)}\propto\frac{\beta}{N}S(\alpha)e^{-\beta u\Delta h}.
\end{equation}
The peak-shift optimization maximizes $\alpha S(\alpha)$, which scales as $\alpha^{1-1/z}$ for small $\alpha$ and decays exponentially for large $\alpha$ in the absence of zero modes. Its finite optimum gives the prefactor $N^{z-1}$ and $A_N=(z-1)/u$. If selection rules replace $u$ by $u_N$ in the finite-size activation factor while the other scaling assumptions hold, then $A_N/A_\infty=zu/u_N$ (e.g., $z/m$ for $m$ soft quasiparticles with additive field costs), rather than Eq.~\eqref{eq:emratio}. The common activation coefficient is therefore essential, and a pinned zero mode requires separate analysis. The quartic benchmark uses a fixed antiperiodic fermionic ensemble rather than a parity-projected periodic-spin Gibbs ensemble. The grids, parity conditions, and optimization details are given in SM, Secs.~S3.C and S4~\cite{SM}.


\onecolumngrid
\clearpage
\renewcommand{\thesection}{S\arabic{section}}
\renewcommand{\theequation}{S\arabic{equation}}
\renewcommand{\thefigure}{S\arabic{figure}}
\renewcommand{\thetable}{S\arabic{table}}
\setcounter{secnumdepth}{2}
\setcounter{tocdepth}{2}
\renewcommand{\thesubsection}{\thesection.\Alph{subsection}}

\setcounter{section}{0}
\setcounter{subsection}{0}
\setcounter{equation}{0}
\setcounter{figure}{0}
\setcounter{table}{0}
\renewcommand{\theHsection}{SM.\arabic{section}}
\renewcommand{\theHsubsection}{SM.\arabic{section}.\arabic{subsection}}
\renewcommand{\theHequation}{SM.\arabic{equation}}
\renewcommand{\theHfigure}{SM.\arabic{figure}}
\renewcommand{\theHtable}{SM.\arabic{table}}
\renewcommand{\citenumfont}[1]{S#1}

\makeatletter
\renewcommand{\p@subsection}{}
\def\@hangfrom@section#1#2#3{\@hangfrom{#1#2}#3}
\def\@hangfroms@section#1#2{#1#2}
\renewcommand{\section}{%
  \@startsection{section}{1}{0pt}%
    {10pt plus 2pt minus 2pt}{5pt plus 1pt}%
    {\normalfont\fontsize{12}{14.4}\selectfont\bfseries\centering}%
}
\renewcommand{\subsection}{%
  \@startsection{subsection}{2}{0pt}%
    {8pt plus 2pt minus 1pt}{4pt plus 1pt}%
    {\normalfont\fontsize{11}{13.2}\selectfont\bfseries\centering}%
}
\renewcommand{\subsubsection}{%
  \@startsection{subsubsection}{3}{0pt}%
    {8pt plus 2pt minus 1pt}{3pt plus 1pt}%
    {\normalfont\fontsize{10}{12}\selectfont\bfseries\itshape\raggedright}%
}
\makeatother

\setlength{\textfloatsep}{9pt plus 2pt minus 2pt}
\setlength{\floatsep}{8pt plus 2pt minus 2pt}
\setlength{\intextsep}{8pt plus 2pt minus 2pt}
\setlength{\abovedisplayskip}{6pt plus 2pt minus 2pt}
\setlength{\belowdisplayskip}{6pt plus 2pt minus 2pt}
\setlength{\abovedisplayshortskip}{3pt plus 2pt}
\setlength{\belowdisplayshortskip}{4pt plus 2pt minus 1pt}
\setlength{\jot}{2pt}
\setcounter{topnumber}{2}
\setcounter{bottomnumber}{2}
\setcounter{totalnumber}{3}
\raggedbottom
\linespread{1.00}\selectfont
\hypersetup{linkcolor=prlrefblue,bookmarksnumbered=true,pdfborder={0 0 0}}
\fancypagestyle{supplement}{%
  \fancyhf{}%
  \fancyhead[R]{\normalfont\footnotesize\thepage}%
  \renewcommand{\headrulewidth}{0pt}%
}
\setlength{\headheight}{13pt}
\pagestyle{supplement}

\hypertarget{supplement-start}{}
\pdfbookmark[0]{Supplemental Material}{supplement-title}
\begin{center}
{\Large\bfseries Supplemental Material for\\[2pt]
``Quantum-Battery Readout of Spatial and Dynamical Critical Exponents''\par}
\vspace{0.75em}
{\normalsize Xuezheng Ji$^{1}$ and Qiang Luo$^{1,2}$\par}
\vspace{0.35em}
{\small\itshape $^{1}$College of Physics, Nanjing University of Aeronautics and Astronautics, Nanjing 211106, China\\
$^{2}$Key Laboratory of Aerospace Information Materials and Physics (NUAA), MIIT, Nanjing 211106, China\par}
\end{center}
\thispagestyle{supplement}
\vspace{-0.5em}
{This Supplemental Material provides the derivations and numerical details of the main text. Section S1 establishes the equilibrium signatures of Dzhaparidze--Nersesyan--Pokrovsky--Talapov (DN--PT) criticality and its asymmetric multicritical point. Sections S2 and S3 develop the charging-based readouts of $\bar\beta$ and $z$, respectively. Section S4 tests the readout at a quartic band edge.}

\vspace{0.6em}
\pdfbookmark[1]{Contents}{smcontents}
\begin{center}\large\bfseries Contents\end{center}
\vspace{0.2em}
\begingroup
\color{black}\fontsize{10}{18.0}\selectfont
\setlength{\parindent}{0pt}\setlength{\parskip}{0pt}
\SMTOCMajor{S1}{Identification of DN--PT Criticality}{part:1}
\SMTOCMinor{S1.A}{Energy Spectrum and Phase Diagram}{method:1A}
\SMTOCMinor{S1.B}{Magnetic Gr\"uneisen Scaling}{method:1B}
\SMTOCMinor{S1.C}{Incommensurate Correlations and Chirality}{method:1C}
\SMTOCMinor{S1.D}{Asymmetric Multicritical Point}{method:1D}
\vspace{0.24em}
\SMTOCMajor{S2}{Readout of the Spatial Critical Exponent $\bar{\beta}$}{part:2}
\SMTOCMinor{S2.A}{Exact Charging Dynamics and Occupation Blocking}{method:2A}
\SMTOCMinor{S2.B}{First-Peak Displacement}{method:2B}
\SMTOCMinor{S2.C}{Temporal Interference and Demodulated Node Frequency}{method:2C}
\SMTOCMinor{S2.D}{Mean Storage Deficit}{method:2D}
\vspace{0.24em}
\SMTOCMajor{S3}{Readout of the Dynamical Critical Exponent $z$}{part:3}
\SMTOCMinor{S3.A}{Thermal Scaling of the Storage Deficit}{method:3A}
\SMTOCMinor{S3.B}{Thermodynamic-Limit Peak Drift}{method:3B}
\SMTOCMinor{S3.C}{Finite-Size Peak Drift and the Slope Ratio}{method:3C}
\vspace{0.24em}
\SMTOCMajor{S4}{Beyond DN--PT Criticality: A Quartic Band Edge}{part:4}
\SMTOCMinor{S4.A}{Quartic Dispersion and Fermi-Pocket Formation}{method:4A}
\SMTOCMinor{S4.B}{Incommensurate Correlations and Spatial Scaling}{method:4B}
\SMTOCMinor{S4.C}{Storage-Deficit Readout of $\bar{\beta}=1/4$}{method:4C}
\SMTOCMinor{S4.D}{Thermal and Finite-Size Readout of $z=4$}{method:4D}
\vspace{0.24em}
\noindent\hbox to\linewidth{\hyperref[sm:references]{\bfseries\color{black}References}\nobreak\leaders\hbox to0.60em{\hss.\hss}\hfill\nobreak\hyperref[sm:references]{\color{black}\pageref*{sm:references}}}\par
\endgroup

\clearpage

\section{Identification of DN--PT Criticality}
\label{part:1}

{ We establish equilibrium benchmarks for the quadratic DN--PT edge and its distinct asymmetric multicritical point.}

\subsection{Energy Spectrum and Phase Diagram}
\label{method:1A}
\label{sec:S1A}

\begin{figure}[!b]
\centering
\hypertarget{smfig:S1}{}
\SMFigureGraphic[0.80\linewidth]{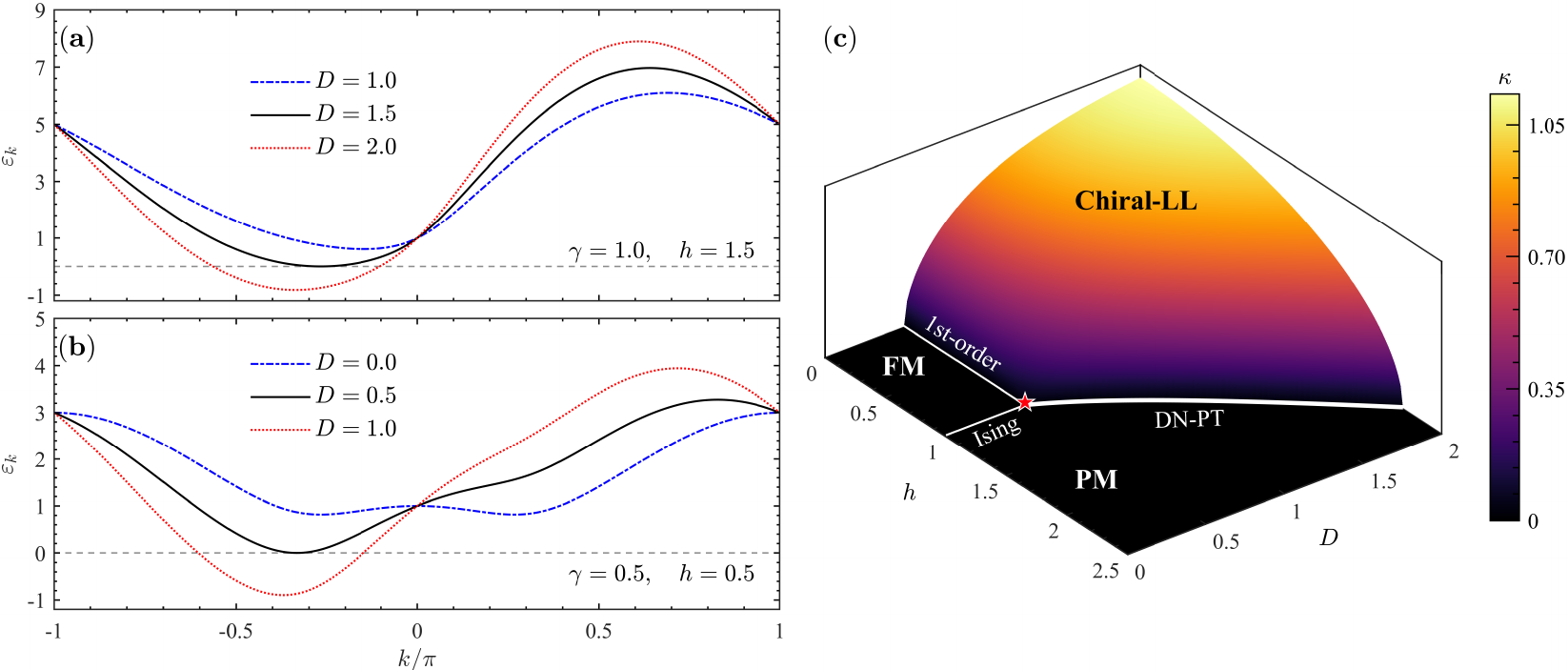}
\caption{Signed quasiparticle dispersions and ground-state phase diagram ($J=1$).
(a) $\varepsilon_k$ at $(\gamma,h)=(1,1.5)$ for $D=1,1.5,2$.
(b) $\varepsilon_k$ at $(\gamma,h)=(0.5,0.5)$ for $D=0,0.5,1$.
(c) FM (ferromagnetic), PM (paramagnetic), and chiral Luttinger liquid (LL)
phases at $\gamma=0.5$, with the three boundaries meeting at $(D,h)=(0.5,1)$.}
\label{fig:S1}
\end{figure}

Throughout this Supplemental Material, we set $J=\hbar=k_B=1$ unless otherwise specified.
{ The anisotropic extension of main-text Eq.~(1), with Dzyaloshinskii--Moriya (DM) interaction, is}
\begin{equation}\label{eq:S1_model}
\mathcal H(h)=-\sum_j\left[\tfrac{1+\gamma}{2}\sigma_j^x\sigma_{j+1}^x+
\tfrac{1-\gamma}{2}\sigma_j^y\sigma_{j+1}^y+h\sigma_j^z+\tfrac D2
(\sigma_j^x\sigma_{j+1}^y-\sigma_j^y\sigma_{j+1}^x)\right].
\end{equation}
For $0<\gamma\le1$, $D,h\ge0$, Jordan--Wigner diagonalization~\cite{SMLieb1961} (see Sec.~\ref{method:2A}) gives
\begin{equation}\label{eq:S1_dispersion}
\varepsilon_k=2R_k+2D\sin k,\qquad R_k=\sqrt{(h-\cos k)^2+\gamma^2\sin^2k}.
\end{equation}
Set $\varrho=\sqrt{D^2-\gamma^2}$ and $h_c=\sqrt{1+\varrho^2}$ for $D>\gamma$. The soft-branch zeros solve $(h-\cos k)^2=\varrho^2\sin^2k$, hence
\begin{equation}\label{eq:S1_Fermi_roots}
\cos k_F^\pm=(h\pm\varrho\sqrt{h_c^2-h^2})/h_c^2.
\end{equation}
The negative-energy pocket is bounded by these roots on $k<0$. The FM--PM, FM--chiral LL, and chiral LL--PM boundaries are respectively $h=1$ ($D<\gamma$), $D=\gamma$ ($h<1$), and $h=h_c$ ($D>\gamma$), meeting at $(D,h)=(\gamma,1)$ [\SMFigureRef{S1}]. { The last is an ordinary DN--PT transition~\cite{SMDzhaparidze1978,SMPokrovsky1979}, associated with the negative-energy pocket underlying the Ising energy-carrying phase~\cite{SMAntal1997,SMLuo2022}.} For $1<h<h_c$, $k_F^\pm=k_c\pm q_F$, where $k_c=-\arctan\varrho$ and $q_F=\arccos(h/h_c)$. At the merger, rationalization of $2(R_k+D\sin k)$ using $R_k^2-D^2\sin^2k=(h_c\cos k-1)^2+2(h-h_c)(h_c-\cos k)+(h-h_c)^2$ gives
\begin{equation}\label{eq:S1_low_energy}
\varepsilon_{k_c+q}=u(h-h_c)+cq^2+\mathcal{O}((h-h_c)^2,(h-h_c)q,q^3),\quad
u=\frac{2\varrho}{D},\quad c=\frac{\varrho h_c}{D}.
\end{equation}
Here $q=k-k_c$, $z=2$, and $\nu=1/2$. For the main-text Ising limit, $h_c=D$ and $c=\varrho$. The exact pocket width ($k_1=k_F^-$, $k_2=k_F^+$ in the main text) is
\begin{equation}\label{eq:S1_Q}
Q=k_F^+-k_F^-=2q_F=2\arccos(h/h_c)=2\sqrt{2/h_c}(h_c-h)^{1/2}+\mathcal{O}((h_c-h)^{3/2}).
\end{equation}
Section~\ref{method:1C} identifies this width with the physical correlation wavevector.

\subsection{Magnetic Gr\"uneisen Scaling}
\label{method:1B}
\label{sec:S1B}

\subsubsection*{Exact Thermodynamic Responses}
\label{subsec:S2A}

The magnetic Gr\"uneisen ratio probes quantum criticality~\cite{SMLuo2022,SMZhu2003,SMGarst2005,SMZhang2019,SMDing2021}. Each signed fermionic mode has partition function $2\cosh(\varepsilon_k/2T)$, so the thermodynamic free-energy density is $f=f_{\rm bg}+f_T$, with

\begin{equation}
\label{eq:S2_thermal_f}
f_T(T,h,D) =-\frac{T}{2\pi}\int_{-\pi}^{\pi} \ln\bigl(1+e^{-\varepsilon_k/T}\bigr)\,dk,\qquad f_{\mathrm{bg}}(h,D) =-\frac{1}{4\pi}\int_{-\pi}^{\pi}\varepsilon_k\,dk =-\frac{1}{\pi}\int_0^\pi R_k\,dk.
\end{equation}
{ Using $\ln[2\cosh(y/2)]=y/2+\ln(1+e^{-y})$, the $T\to0^+$ limit retains the occupied pocket:}

\begin{equation}
\label{eq:S2_fermisea}
f(0,h,D)=-\frac{1}{4\pi}\int_{-\pi}^{\pi}|\varepsilon_k|\,dk=f_{\mathrm{bg}}+\frac{1}{2\pi} \int_{\varepsilon_k<0}\varepsilon_k\,dk.
\end{equation}
For $D>\gamma$, $0<h<h_c$, the positive paired-momentum pocket is $p_L<p<p_R$, with $p_0=\arctan\varrho$, $p_L=|p_0-q_F|$, and $p_R=p_0+q_F$. At fixed $D,\gamma$, $\Gamma_h=-\alpha_h/C_h$ with $\alpha_h=(\partial_h S)_T$. Differentiation gives

\begin{equation}
\label{eq:S2_exact_response}
\begin{gathered}
C_h=\frac{1}{8\pi T^2}\int_{-\pi}^{\pi} \varepsilon_k^2\operatorname{sech}^2 \!\left(\frac{\varepsilon_k}{2T}\right)dk,\\
\alpha_h=-\frac{1}{8\pi T^2}\int_{-\pi}^{\pi} \varepsilon_k\,\partial_h\varepsilon_k\operatorname{sech}^2 \!\left(\frac{\varepsilon_k}{2T}\right)dk,
\end{gathered}
\end{equation}
{ Here $\partial_h\varepsilon_k=2(h-\cos k)/R_k$; the signed product $\varepsilon_k\partial_h\varepsilon_k$ must be retained.}

\subsubsection*{Universal Crossover Function}
\label{subsec:S2B}

At fixed $D>\gamma>0$, only the quadratic branch in Eq.~\eqref{eq:S1_low_energy} is soft. Writing $\Delta h=h-h_c$, its singular free energy is

\begin{equation}
\label{eq:S2_scaling_integral}
f_{\mathrm{s}}(T,\Delta h)
=-\frac{T}{2\pi}\int_{-\infty}^{\infty}
 \ln\!\left[1+\exp\!\left(-\frac{cq^2+u\Delta h}{T}\right)\right]dq.
\end{equation}
At fixed $X=-u\Delta h/T$, $q\sim\sqrt{T/c}$. Rescaling $t=q\sqrt{c/T}$ and integrating by parts gives $\int_{-\infty}^{\infty}\ln(1+e^{X-t^2})dt=\sqrt\pi\,\Phi_{3/2}(X)$, where

\begin{equation}
\label{eq:S2_phi_def}
\Phi_s(X)=\frac{1}{\Gamma(s)}
 \int_0^\infty\frac{y^{s-1}}{1+e^{y-X}}\,dy,
\qquad s>0.
\end{equation}
Equivalently, $\Phi_s(X)=-\operatorname{Li}_s(-e^X)$. Substitution yields

\begin{equation}
\label{eq:S2_fs_phi}
f_{\mathrm{s}}(T,\Delta h)
=-\frac{T^{3/2}}{2\sqrt{\pi c}}\,\Phi_{3/2}(X),
\qquad X=\frac{u(h_c-h)}{T}.
\end{equation}
Using $S=-\partial_T f$, $C_h=T\partial_T S$, $\partial_T X=-X/T$, and $\Phi_s'=\Phi_{s-1}$, we obtain

\begin{equation}
\label{eq:S2_entropy_cv}
S_{\mathrm{s}} =\frac{T^{1/2}}{2\sqrt{\pi c}} \left[\frac32\Phi_{3/2}(X)-X\Phi_{1/2}(X)\right],\qquad C_{h,\mathrm{s}} =\frac{T^{1/2}}{2\sqrt{\pi c}} \left[\frac34\Phi_{3/2}(X)-X\Phi_{1/2}(X) +X^2\Phi_{-1/2}(X)\right].
\end{equation}
Here $\Phi_{-1/2}=\partial_X\Phi_{1/2}$. With $\partial_h X=-u/T$,

\begin{equation}
\label{eq:S2_alpha}
\alpha_{h,\mathrm{s}}
=-\frac{u\,T^{-1/2}}{2\sqrt{\pi c}}
\left[\frac12\Phi_{1/2}(X)-X\Phi_{-1/2}(X)\right].
\end{equation}
The resulting crossover function is

\begin{equation}
\label{eq:S2_gamma_scaling}
\Gamma_h(T,h)
\simeq\frac{u}{T}
\frac{\tfrac12\Phi_{1/2}(X)-X\Phi_{-1/2}(X)}
{\tfrac34\Phi_{3/2}(X)-X\Phi_{1/2}(X)
 +X^2\Phi_{-1/2}(X)}.
\end{equation}
Smooth parameter derivatives of $u,c$ are subleading at fixed $X$; the expansion excludes $D=\gamma$.

\subsubsection*{Critical and Low-Temperature Asymptotes}
\label{subsec:S2C}

\begin{figure}[t]
\centering
\hypertarget{smfig:S2}{}
\SMFigureGraphic[0.80\linewidth]{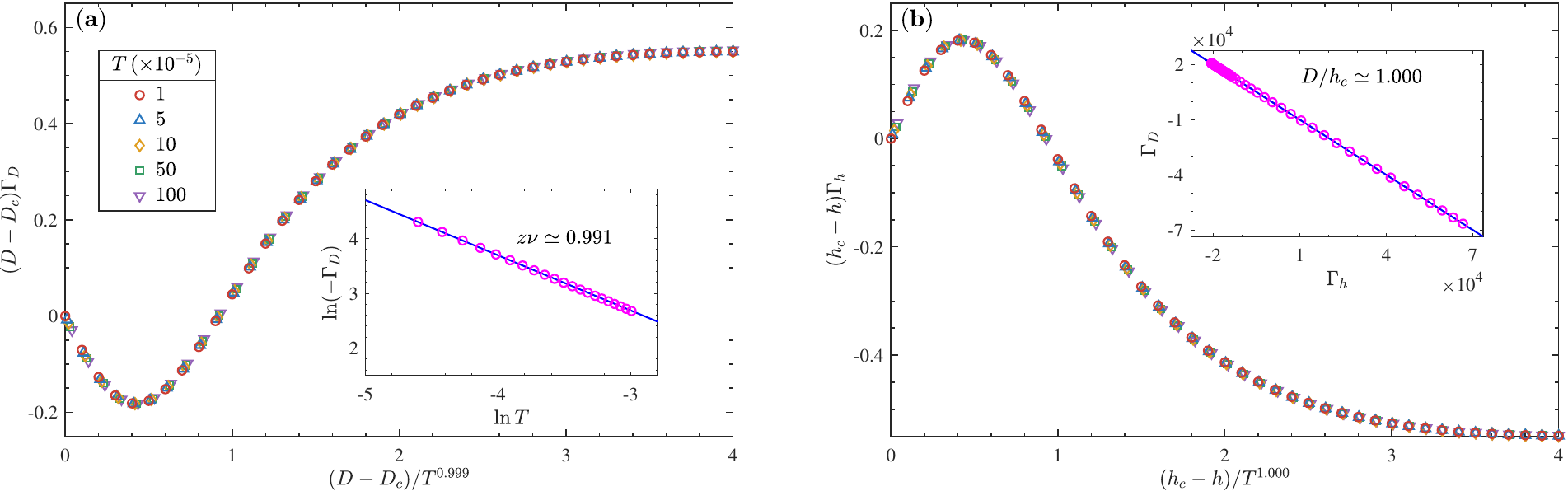}
\caption{Gr\"uneisen scaling at the DN--PT boundary ($J=\gamma=1$,
$D_c=h_c=\sqrt2$). (a) $\Gamma_D(D-D_c)$ at fixed $h=\sqrt2$;
inset: critical fit of $\ln(-\Gamma_D)$ versus $\ln T$ ($0.012\le T\le0.022$).
(b) $\Gamma_h(h_c-h)$ at fixed $D=\sqrt2$; inset: comparison with
$\Gamma_D/\Gamma_h=-1$ at $T=10^{-5}$.
Both collapses use $T=(1,5,10,50,100)\times10^{-5}$ and independent fits to unshifted data.}
\label{fig:S2}
\end{figure}

At $X=0$, $\Phi_s(0)=\eta(s)=(1-2^{1-s})\zeta(s)$ (Dirichlet eta function), giving

\begin{equation}
\label{eq:S2_critical_asymptote}
C_h(T,h_c)\simeq \frac{3\eta(3/2)}{8\sqrt{\pi c}}T^{1/2},\qquad \alpha_h(T,h_c)\simeq -\frac{u\eta(1/2)}{4\sqrt{\pi c}}T^{-1/2},\qquad \Gamma_h(T,h_c)\simeq \frac{2u\eta(1/2)}{3\eta(3/2)}T^{-1}.
\end{equation}
For $\gamma=1$, $u=2\varrho/D$ and $\eta(1/2)/\eta(3/2)=-\sqrt2\,\zeta(1/2)/\zeta(3/2)$, hence

\begin{equation}
\label{eq:S2_main_gr}
\Gamma_h(T,h_c)
\simeq-\frac{4\sqrt2\,\varrho}{3D}
\frac{\zeta(1/2)}{\zeta(3/2)}\,T^{-1}.
\end{equation}
This is Eq.~(A1) of the main text. At $D=\sqrt2$ its coefficient is {$0.745352$}, versus $0.747126,0.745793,0.745440$ from the lattice at $T=2\times10^{-3},5\times10^{-4},10^{-4}$. The crossover predicts $z\nu=1$. On the PM side, $\delta=h-h_c>0$ and $\Phi_s(X)\sim e^X$ as $X=-u\delta/T\to-\infty$, yielding

\begin{equation}
\label{eq:S2_PM_limit}
f_{\mathrm{s}}
\simeq-\frac{T^{3/2}}{2\sqrt{\pi c}}
 e^{-u\delta/T},\qquad
\Gamma_h\longrightarrow\frac{1}{\delta}.
\end{equation}
On the chiral LL side, $\delta=h_c-h>0$ and the Sommerfeld expansion at $X=u\delta/T\gg1$ gives

\begin{equation}
\label{eq:S2_CLL_limit}
f_{\mathrm{s}} =-\frac{2}{3\pi\sqrt c}(u\delta)^{3/2} -\frac{\pi T^2}{12\sqrt{c u\delta}}+\mathcal{O}(T^4),\qquad C_h\simeq\frac{\pi T}{6\sqrt{c u\delta}},\qquad \Gamma_h\longrightarrow-\frac{1}{2\delta}.
\end{equation}
The zero-temperature term equals $(2\pi)^{-1}\int_{-\sqrt{u\delta/c}}^{\sqrt{u\delta/c}}(cq^2-u\delta)\,dq$. These limits require $T\ll u\delta$, whereas the critical divergence takes $X=0$. At fixed $h,\gamma$, $\partial_D X=u(D/h_c)/T+\mathcal{O}(1)$, so the DM Gr\"uneisen ratio obeys

\begin{equation}
\label{eq:S2_gamma_D}
\Gamma_D\simeq-\frac{D}{h_c}\,\Gamma_h.
\end{equation}
For $\gamma=1$, $\Gamma_D\simeq-\Gamma_h$ (\SMFigureRef{S2}).

For the collapse in Fig.~1(b) and Fig.~S2, the collapse exponent $\lambda$ (expected to equal $1/(z\nu)$) is varied in the interval $[0.75,1.25]$ to minimize the variance among interpolated curves on a common rescaled interval $[0.2,3.3]$ (90 points). The raw detuning scan includes 400 logarithmic points from $10^{-8}$ to $0.18$, plus zero; the five temperatures are $(1,5,10,50,100)\times10^{-4}$ for Fig.~1(b) and $(1,5,10,50,100)\times10^{-5}$ for Fig.~S2. Critical Gr\"uneisen slopes are obtained from $0.012\le T\le0.022$. The lattice quadrature uses a uniform momentum step not exceeding $5\times10^{-4}$; entropy derivatives and grid refinement provide independent checks.

\subsection{Incommensurate Correlations and Chirality}
\label{method:1C}
\label{sec:S1C}

To identify the physical wavevector, fix $D>\gamma>0$, $1<h<h_c$, and take the thermodynamic limit before $r\to\infty$. The positive paired-momentum endpoints are $p_{L,R}=p_0\mp q_F$. With $\sigma_j^z=1-2n_j$ and $c_j=N^{-1/2}\sum_k e^{ikj}c_k$, the negative signed branch at $k<0$ corresponds to the occupied original-fermion state $|1_p,0_{-p}\rangle$ at $p>0$.

Let $G(r)=\langle c_j^\dagger c_{j+r}\rangle$ and $\mathcal F(r)=\langle c_jc_{j+r}\rangle$. Outside the pocket, the BCS occupations are $[1-(h-\cos p)/R_p]/2$; inside, $n_p=1$, $n_{-p}=0$ and pairing vanishes. Thus

\begin{equation}
\label{eq:S3_green_decomposition}
G(r)=G_{\mathrm{BCS}}(r)+\frac{1}{2\pi} \int_{p_L}^{p_R}\!dp\, \left[\frac{h-\cos p}{R_p}\cos(pr)+i\sin(pr)\right],\quad \mathcal F(r)=\mathcal F_{\mathrm{BCS}}(r) +\frac{\gamma}{2\pi}\int_{p_L}^{p_R}\!dp\, \frac{\sin p}{R_p}\sin(pr).
\end{equation}
In the chosen pairing phase,
\begin{equation*}
G_{\rm BCS}(r)=\int_0^\pi\frac{dp}{2\pi}\left[1-\frac{h-\cos p}{R_p}\right]\cos(pr),\qquad
\mathcal F_{\rm BCS}(r)=-\int_0^\pi\frac{dp}{2\pi}\frac{\gamma\sin p}{R_p}\sin(pr).
\end{equation*}
Both backgrounds decay exponentially at large $r$ for $h>1$.

The real BCS background implies the exact identity, for integer $r\ne0$,

\begin{equation}
\label{eq:S3_imaginary_green}
\operatorname{Im}G(r) =\frac{1}{2\pi}\int_{p_L}^{p_R}\sin(pr)\,dp=\frac{\cos(p_Lr)-\cos(p_Rr)}{2\pi r} =\frac{\sin(p_0r)\sin(q_Fr)}{\pi r}.
\end{equation}
At both endpoints $R_p=D\sin p$ and $h-\cos p=\varrho\sin p$. Integrating the smooth factors by parts in Eq.~\eqref{eq:S3_green_decomposition} gives

\begin{equation}
\label{eq:S3_green_asymptotic}
G(r)=\frac{\sin(q_Fr)}{\pi r} \left[\frac{\varrho}{D}\cos(p_0r)+i\sin(p_0r)\right] +\mathcal{O}(r^{-2}),\qquad \mathcal F(r)=\frac{\gamma}{D} \frac{\sin(p_0r)\sin(q_Fr)}{\pi r}+\mathcal{O}(r^{-2}).
\end{equation}
The expansion is at fixed field, not uniform for $q_Fr\to0$. Wick's identity~\cite{SMLieb1961,SMBarouch1971} $C_c^{zz}(r)=4(|\mathcal F(r)|^2-|G(r)|^2)$ cancels the carrier: $\gamma^2/D^2-1=-\varrho^2/D^2$ is the coefficient of $\sin^2(p_0r)$ and equals that of $\cos^2(p_0r)$. Hence

\begin{equation}
\label{eq:S3_czz}
C_c^{zz}(r)
=-\frac{2\varrho^2}{\pi^2D^2}
\frac{1-\cos(2q_Fr)}{r^2}+\mathcal{O}(r^{-3}).
\end{equation}
Equation~(2) of the main text follows for $\gamma=1$. The physical correlation oscillates at the difference momentum $Q=2q_F$ of Eq.~\eqref{eq:S1_Q}, not at the carrier $p_0$; its onset defines $\bar\beta=1/2$, distinct from $\nu$ in definition. The vector chirality $\kappa=\langle\sigma_j^x\sigma_{j+1}^y-\sigma_j^y\sigma_{j+1}^x\rangle=4\operatorname{Im}G(1)$ also satisfies $\kappa=-2\partial_De_0$. Equation~\eqref{eq:S3_imaginary_green} gives

\begin{equation}
\label{eq:S3_chirality_exact}
\kappa(h,D,\gamma) =\frac{2}{\pi}\int_{p_L}^{p_R}\sin p\,dp =\frac{4}{\pi}\sin p_0\sin q_F=\frac{4\varrho}{\pi h_c^2}\sqrt{h_c^2-h^2}.
\end{equation}
The result holds for $0<h<h_c$ using $p_L=|p_0-q_F|$ below $h=1$. Near closure, $\kappa=4\sqrt2\varrho(h_c-h)^{1/2}/(\pi h_c^{3/2})+\mathcal{O}((h_c-h)^{3/2})=(2\varrho/\pi h_c)Q+\mathcal{O}(Q^3)$. It vanishes for $h\ge h_c$ or $D\le\gamma$.

\paragraph*{Numerical extraction of the wavevector.}
{ For main-text Fig.~1(c), the lattice Green functions are integrated between numerical roots of the signed spectrum and the Brillouin-zone boundaries. Fitting $r^2 C_c^{zz}(r)$ to a constant plus a cosine ($35\le r\le240$) determines $Q$ without imposing the pocket width. The log--log regression uses $h=1.20,1.25,1.30,1.35$. Gauss--Legendre order 700 is checked at 1000 and against adaptive integration; an alternative fit uses $50\le r\le240$.}

\subsection{Asymmetric Multicritical Point}
\label{method:1D}
\label{sec:S1D}

\begin{figure}[!htbp]
\centering
\hypertarget{smfig:S3}{}
\SMFigureGraphic[0.80\linewidth]{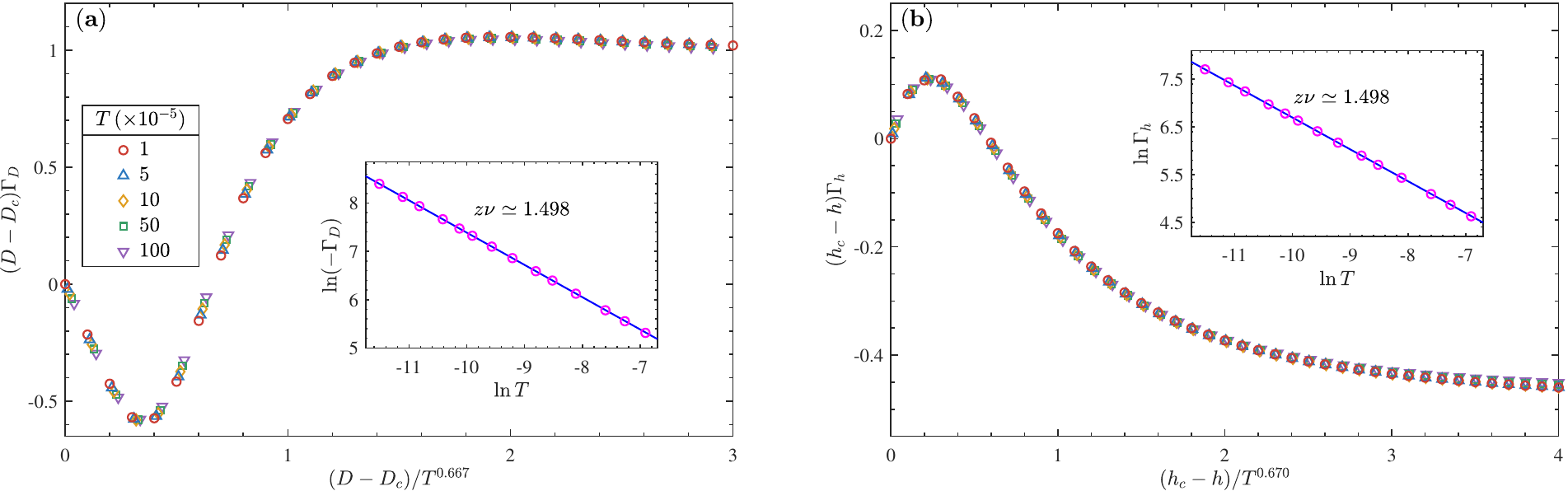}
\caption{Gr\"uneisen scaling at the asymmetric multicritical point
($J=\gamma=D_c=h_c=1$). (a) $\Gamma_D(D-D_c)$ at fixed $h=1$ ($D>D_c$).
(b) $\Gamma_h(h_c-h)$ at fixed $D=1$ ($h<h_c$).
Both panels use $T=(1,5,10,50,100)\times10^{-5}$;
insets test the critical $T^{-2/3}$ divergence of $-\Gamma_D$ and $\Gamma_h$, respectively.}
\label{fig:S3}
\end{figure}

{ At the asymmetric point $(h,D)=(1,\gamma)$, Eq.~\eqref{eq:S1_low_energy} fails, producing distinct Gr\"uneisen responses (\SMFigureRef{S3}).} For $D=\gamma$, rationalizing the slow branch gives $\varepsilon_-=2(h-\cos p)^2/(R_p+\gamma\sin p)$, hence
\begin{equation}\label{eq:S4_branches}
\varepsilon_+=4\gamma p+\mathcal{O}(p^3),\qquad\varepsilon_-=p^3/(4\gamma)+\mathcal{O}(p^5).
\end{equation}
The two branches have $z_+=1$ and $z_-=3$. At the meeting point,
\begin{equation}\label{eq:S4_field_derivatives}
\partial_h\varepsilon_-=p/\gamma+\mathcal{O}(p^3),\qquad\partial_D\varepsilon_-=-2p+\mathcal{O}(p^3).
\end{equation}
The cubic branch dominates Eq.~\eqref{eq:S2_exact_response}. With $v=p^3/(8\gamma T)$ and $\mathcal A(s)=\int_0^\infty v^s\operatorname{sech}^2v\,dv=2^{1-s}\Gamma(s+1)\eta(s)$, the leading responses are
\begin{align}
C_h&\simeq\frac{\gamma^{1/3}\mathcal A(4/3)}{3\pi}T^{1/3},\qquad
\alpha_h\simeq-\frac{\gamma^{-1/3}\mathcal A(2/3)}{3\pi}T^{-1/3},\notag\\
\Gamma_h&\simeq\gamma^{-2/3}\frac{\mathcal A(2/3)}{\mathcal A(4/3)}T^{-2/3},\qquad
\Gamma_D\simeq-2\gamma\Gamma_h.\label{eq:S4_GR_result}
\end{align}
Thus the unusual Gr\"uneisen exponent follows from the cubic dispersion and the vanishing field coupling, rather than a constant activation coefficient. For detunings $\delta h=h-1$, $\delta D=D-\gamma$ of order $p^2$, $\varepsilon_-\simeq(\delta h+p^2/2)^2/(\gamma p)-2\delta Dp$. The collapse variables are $\delta h/T^{2/3}$ and $\delta D/T^{2/3}$. In Fig.~S3 the collapse exponent is instead expected to be $2/3$; the fit varies $\lambda\in[0.45,0.88]$ on 500 logarithmic field points down to $10^{-9}$, with 600 extra positive momenta in $[10^{-8},0.1]$; critical fits use $10^{-5}\le T\le10^{-4}$.

\clearpage
\section{\texorpdfstring{Readout of the Spatial Critical Exponent $\bar{\beta}$}{Readout of the Spatial Critical Exponent beta-bar}}
\label{part:2}

{ The three spatial readouts isolate different features of the same blocked-pocket contribution.}

\subsection{Exact Charging Dynamics and Occupation Blocking}
\label{method:2A}
\label{sec:S2A}

\label{subsec:S5A}

Following Ref.~\cite{SMGrazi2024}, the field follows the double quench $h_0\to h_0+h_1\to h_0$; the ground state
$|\Psi_0\rangle$ of $\mathcal H_A=\mathcal H(h_0)$ evolves under
$\mathcal H_B=\mathcal H(h_0+h_1)$ for a duration $t$. The stored
energy is $W_D(t)=\langle\Psi_0|e^{i\mathcal H_Bt}\mathcal H_A
e^{-i\mathcal H_Bt}|\Psi_0\rangle-E_0$. The main-text calculations use
$\gamma=1$ and $h_1=5$, while the expressions below also hold for
$0<\gamma\leq1$.

For the Fourier convention of Sec.~\ref{method:1C}, the Jordan--Wigner transformation~\cite{SMLieb1961,SMPfeuty1970,SMLuo2018} of Eq.~\eqref{eq:S1_model} gives, for $0<p<\pi$,
\begin{align}\label{eq:jw_block}
\mathcal H_p={}&2(h-\cos p)(n_p+n_{-p}-1)-2D\sin p(n_p-n_{-p})\notag\\
&-2i\gamma\sin p(c_p^\dagger c_{-p}^\dagger-c_{-p}c_p).
\end{align}
The pair Hilbert space splits into $\{|0,0\rangle,|1,1\rangle\}$ and $\{|1,0\rangle,|0,1\rangle\}$. The latter are field-independent eigenstates; the field and pairing terms act nontrivially only in the former. The even energies are $\pm2R_p^{(\upsilon)}$, where
$R_p^{(\upsilon)}=[(h_0+\upsilon h_1-\cos p)^2+\gamma^2\sin^2p]^{1/2}$ for $\upsilon=0,1$, labeling the initial and charging Hamiltonians, respectively.
{ The odd energies are $\pm2D\sin p$. A field quench rotates the even-sector Bloch vector without mixing parities; an odd ground state ($R_p^{(0)}<D\sin p$) remains uncharged. The DM term changes the initial occupations without altering the even-sector matrix elements or frequencies~\cite{SMWang2018}.}

Up to a common basis rotation, the even block is $\mathcal H_p^{(e,\upsilon)}=2\bm d_p^{(\upsilon)}\cdot\bm\tau$, with $\bm d_p^{(\upsilon)}=(\gamma\sin p,0,h_0+\upsilon h_1-\cos p)$ and Pauli matrices $\bm\tau$. Its evolution operator during the pulse is $U_p^{(1)}=\cos(2R_p^{(1)}t)I-i\sin(2R_p^{(1)}t)\hat{\bm d}_p^{(1)}\cdot\bm\tau$. The probability for transition between the two initial even eigenstates is $|\hat{\bm d}_p^{(0)}\times\hat{\bm d}_p^{(1)}|^2\sin^2(2R_p^{(1)}t)$. { This follows from $\operatorname{Tr}(P_p^{(0,+)}U_p^{(1)}P_p^{(0,-)}[U_p^{(1)}]^\dagger)$ with $P_p^{(0,\pm)}=(I\pm\hat{\bm d}_p^{(0)}\cdot\bm\tau)/2$. Multiplication by $4R_p^{(0)}$ gives positive work from the lower even state and negative work from the upper; odd states are inert. The soft energy $2(R_p^{(0)}-D\sin p)$ sets an \emph{occupation} threshold, not a vanishing even-sector transition energy.}

{ In the left inset of main-text Fig.~2(a), the lower even level defines the reference. The upper even and lower odd levels have relative energies $4R_p^{(0)}$ and $2(R_p^{(0)}-D\sin p)$; the odd level crosses zero at the pocket edges. The horizontal even levels omit their smooth relative momentum dependence.}

The squared sine of the angle between the two even-sector Bloch
vectors and the associated charging kernel are
\begin{equation}
\label{eq:S5_kernel}
\sin^2\vartheta_p
=\frac{h_1^2\gamma^2\sin^2p}{[R_p^{(0)}]^2[R_p^{(1)}]^2},
\qquad
K_p=\frac{2h_1^2\gamma^2\sin^2p}{R_p^{(0)}[R_p^{(1)}]^2}.
\end{equation}
For the true zero-temperature ground state, the active-channel
factor is $F_{0,p}=\Theta(R_p^{(0)}-D\sin p)$, which vanishes precisely
inside the occupied pocket. The thermodynamic-limit charging
response thus reads
\begin{equation}
\label{eq:S5_timework}
\frac{W_D(t)}{N}
=\int_0^\pi\frac{dp}{2\pi}\,K_pF_{0,p}
\left[1-\cos(4R_p^{(1)}t)\right].
\end{equation}
{ The factor $1/(2\pi)$ counts positive paired momenta without doubling. For $R_p^{(1)}>0$, $\overline W_D/N=\int_0^\pi K_pF_{0,p}\,dp/(2\pi)$.}

For the reference $D=0$ at the same $h_0,h_1,\gamma$, the kernel and charging frequencies are unchanged. Define $w_D(t)=W_D(t)/N$, $\Delta w(t)=w_0(t)-w_D(t)$, $p_\pm=p_0\pm Q/2$, and $\Omega_p\equiv\Omega(p)=4R_p^{(1)}$. For $1<h_0<h_c$ the exact difference is the pocket integral
\begin{equation}\label{eq:S5_packet_exact}
\Delta w(t)=\int_{p_-}^{p_+}\frac{dp}{2\pi}K_p[1-\cos(\Omega_pt)].
\end{equation}
{ The subtraction at equal $h_0$ cancels the smooth background of main-text Eq.~(3) exactly. Since $h_0=h_c\cos(Q/2)$, $h_0-h_c=-h_cQ^2/8+\mathcal{O}(Q^4)$. The symmetric pocket integral of a smooth $L(p,h_0)$ obeys}
\begin{equation}\label{eq:pocket_expansion}
\int_{p_-}^{p_+}L(p,h_0)\,dp=Q L_c+Q^3\left[\frac{\partial_p^2 L_c}{24}-\frac{h_c\partial_{h_0} L_c}{8}\right]+\mathcal{O}(Q^5),
\end{equation}
where $L_c=L(p_0,h_c)$, $K_c=K(p_0,h_c)$, $R_c^{(\upsilon)}=R_{p_0}^{(\upsilon)}|_{h_0=h_c}$, $\Omega_c=4R_c^{(1)}$, and all derivatives are evaluated there. The stated remainder assumes four continuous momentum derivatives and smooth field dependence. This expansion is valid for fixed time; it must not be used uniformly at times of order $Q^{-1}$. The magnetization readout follows independently from $\mathcal H_B=\mathcal H_A-h_1M_z$, $M_z=\sum_j\sigma_j^z$, and conservation of $\langle \mathcal H_B\rangle$ during charging:
\begin{equation}\label{eq:sm_magnetization}
 W_D(t)=h_1[\langle M_z(t)\rangle-\langle M_z(0)\rangle].
\end{equation}
The identity applies to any initial state, including the Gibbs state, with stored energy defined relative to its initial expectation of $\mathcal H_A$.

\subsection{First-Peak Displacement}
\label{method:2B}

The first charging maximum is a finite-time observable. Applying Eq.~\eqref{eq:pocket_expansion} to $L=K_p[1-\cos(\Omega_pt)]$ at fixed $t$ gives
\begin{equation}
\label{eq:S5_time_difference}
\frac{W_0(t)-W_D(t)}{N}
=\frac{K_cQ}{2\pi}
\left[1-\cos(\Omega_ct)\right]+\mathcal{O}(Q^3).
\end{equation}
Let $t_s^{(0)}(h_0)$ and $t_s^{(D)}(h_0)$ denote the nondegenerate first
local maxima of the reference and DM charging curves at the
same initial field. At $h_0=h_c$ they coincide at $t_c$, and
we define the positive reference curvature
$\mathcal C=-\partial_t^2[W_0(t)/N]_{t=t_c,h_0=h_c}>0$.
Write the stationarity condition as $w_0'(t_s^{(D)})-\partial_t\Delta w(t_s^{(D)})=0$. Since $w_0'(t_s^{(0)})=0$ and $w_0''(t_s^{(0)})=-\mathcal C+\mathcal{O}(Q^2)$, the implicit function theorem gives a smooth nearby extremum for sufficiently small $Q$. For an isolated first maximum with no earlier competing extremum, its ordering is preserved. To first order, $\mathcal C\Delta t_s=\partial_t\Delta w(t_c)+\mathcal{O}(Q^2)$, yielding
\begin{equation}
\label{eq:S5_first_peak}
\Delta t_s\equiv t_s^{(0)}-t_s^{(D)}
=\frac{K_c\Omega_c\sin(\Omega_ct_c)}{2\pi\mathcal C}
\,Q+\mathcal{O}(Q^2).
\end{equation}
This is Eq.~(4) of the main text. The curvature itself is accessible from the unblocked reference,
\begin{equation}\label{eq:peak_curvature}
\mathcal C=-\int_0^\pi\frac{dp}{2\pi}\,K_p\Omega_p^2\cos(\Omega_pt_c)\bigg|_{h_0=h_c},\qquad
\int_0^\pi\frac{dp}{2\pi}\,K_p\Omega_p\sin(\Omega_pt_c)\bigg|_{h_0=h_c}=0.
\end{equation}
The smooth field dependence of $t_s^{(0)}$ is $\mathcal{O}(h_c-h_0)=\mathcal{O}(Q^2)$ and cannot produce the leading $\mathcal{O}(Q)$ displacement. The continuum approximation requires $NQ/(2\pi)\gg1$, or $h_c-h_0\gg\pi^2h_c/(2N^2)$.

\begin{figure}[t]
\centering
\hypertarget{smfig:S4}{}
\SMFigureGraphic[0.50\linewidth]{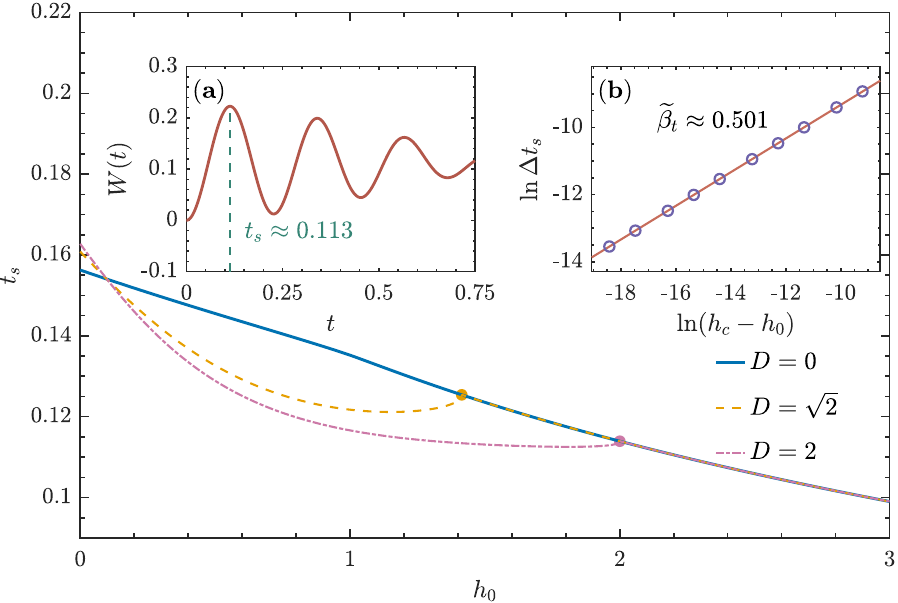}
\caption{Thermodynamic-limit first-peak time $t_s$ at $T=0$, $J=\gamma=1$,
$h_1=5$, and $D=0,\sqrt2,2$ (blue, orange, magenta); vertical guides mark critical fields.
Inset (a): charging trace per spin at $D=2$ and $h_0=1.99$, with its first maximum marked.
Inset (b): log--log fit of $\Delta t_s=t_s(D=0)-t_s(D=\sqrt2)$ at equal $h_0$
over $10^{-8}\le h_c-h_0\le10^{-4}$ ($h_c=\sqrt2$), testing the exponent $1/2$.}
\label{fig:S4}
\end{figure}

{ For a nonzero coefficient, the protocol-dependent displacement gives $\widetilde\beta_t=1/2$, whereas the peak time tends to the finite $t_c$. The formulas use bulk occupations; finite periodic spin chains require parity projection. \SMFigureRef{S4} complements main-text Fig.~2(a) with the local trace used to locate $t_s$.}

\subsection{Temporal Interference and Demodulated Node Frequency}
\label{method:2C}
\label{subsec:S5C}
The time-domain interference of the blocked modes is isolated by Eq.~\eqref{eq:S5_packet_exact}. Define $\Delta\overline w=(2\pi)^{-1}\int_{p_-}^{p_+}K_p\,dp$, the infinite-time mean of $\Delta w(t)$. The normalized oscillatory component
of the reference-subtracted signal is then
\begin{equation}
\label{eq:S5_packet_carrier}
S_Q(t)\equiv\frac{\Delta\overline w-\Delta w(t)}{\Delta\overline w}
=\operatorname{Re}\frac{\int_{p_-}^{p_+}dp\,K_p e^{i\Omega_p t}}
{\int_{p_-}^{p_+}dp\,K_p}.
\end{equation}
{ The raw zeros retain the fast carrier. We demodulate using the mean of the \emph{exact} endpoint frequencies,}
\begin{equation}
\label{eq:S5_packet_demodulation}
\begin{split}
\Omega_m(Q)&=\tfrac12(\Omega_{p_+}+\Omega_{p_-}),\\
\mathcal A_Q(t)&=\frac{\int_{p_-}^{p_+}dp\,K_p
 e^{i[\Omega_p-\Omega_m(Q)]t}}
 {\int_{p_-}^{p_+}dp\,K_p},\\
B_Q(t)&=\operatorname{Re}\mathcal A_Q(t),\qquad
S_Q(t)=\operatorname{Re}\bigl[e^{i\Omega_m(Q)t}\mathcal A_Q(t)\bigr].
\end{split}
\end{equation}
{ For the \emph{in-phase demodulated} signal $B_Q$, the first two positive zeros $0<t_1<t_2$ define}
\begin{equation}
\label{eq:S5_packet_frequency_def}
B_Q(t_1)=B_Q(t_2)=0,\qquad
\mathcal T_Q=t_2-t_1,\qquad
f_{\mathrm{node}}=\mathcal T_Q^{-1}.
\end{equation}
The initial lobe $0<t<t_1$ is not counted as a complete
node-to-node interval.

To extract the critical law, one must take the nonuniform
long-time limit $Qt=\mathcal{O}(1)$ rather than expand at fixed $t$.
The exact pocket geometry gives
$h_0=h_c\cos(Q/2)=h_c+\mathcal{O}(Q^2)$.
Put $q=Q/2$ and $p=p_0+qx$, $-1\leq x\leq1$, and define
\begin{equation}
\label{eq:S5_packet_velocity}
v_c\equiv\left.\frac{\partial\Omega_p}{\partial p}\right|_{
  p=p_0,\,h_0=h_c}
=\frac{4\sin p_0\,[h_c+h_1+(\gamma^2-1)\cos p_0]}
{R_c^{(1)}}
=\frac{4\varrho(D^2+h_ch_1)}{h_c^2R_c^{(1)}},
\end{equation}
with the closure scale $R_c^{(1)}$ defined in Sec.~\ref{method:2A}.
For a nonzero $v_c$ and $K_c>0$, the momentum-dependent
quantities admit the symmetric expansions
\begin{equation}
\label{eq:S5_packet_expansions}
\begin{split}
K_{p_0+qx}&=K_c+qK'_c x+\mathcal{O}(q^2),\\
\Omega_{p_0+qx}-\Omega_m
&=v_c qx+\tfrac12\Omega''_c q^2(x^2-1)+\mathcal{O}(q^3).
\end{split}
\end{equation}
Here the derivatives are evaluated at $p_0,h_0=h_c$;
the difference $h_0-h_c=\mathcal{O}(q^2)$ does not affect the leading
terms. At fixed rescaled time $\tau=|v_c|qt=|v_c|Qt/2$,
Eqs.~\eqref{eq:S5_packet_demodulation} and
\eqref{eq:S5_packet_expansions} therefore give
\begin{equation}
\label{eq:S5_packet_sinc}
\lim_{Q\to0^+} B_Q\!\left(\frac{2\tau}{|v_c|Q}\right)
=\frac12\int_{-1}^{1}\!dx\,\cos(\tau x)
=\frac{\sin\tau}{\tau}.
\end{equation}
The first-order correction in $q$ to the real part vanishes:
the kernel correction is proportional to $x\cos(\tau x)$,
whereas the dispersion-curvature correction is proportional
to $(x^2-1)\sin(\tau x)$; both are odd in $x$.
Consequently $B_Q(2\tau/|v_c|Q)=\sin\tau/\tau+\mathcal{O}(Q^2)$
uniformly for bounded $\tau$. Since the zeros of
$\sin\tau/\tau$ at $\tau=n\pi$, $n\geq1$, are simple,
$\tau_n=n\pi+\mathcal{O}(Q^2)$. The first two positive zeros then obey
\begin{equation}
\label{eq:S5_packet_law}
\mathcal T_Q=\frac{2\pi}{|v_c|Q}+\mathcal{O}(Q),\qquad
f_{\mathrm{node}}(Q)=\frac{|v_c|}{2\pi}Q+\mathcal{O}(Q^3).
\end{equation}
This gives Eq.~(5) of the main text. The $\mathcal{O}(Q^3)$ correction relies on the symmetric in-phase demodulation; the endpoint beat frequency has the same leading slope but differs at finite $Q$.

Near pocket closure, the ideal reference-subtracted trace fixes $\Omega_m$ from the midpoint of the positive-frequency support of $S_Q(t)$; demodulating its analytic signal gives $B_Q(t)$ without supplying $Q$. A free log--log fit of $f_{\mathrm{node}}$ versus $h_c-h_0$ then yields $\bar\beta$, without calibrating the smooth nonzero $v_c$ or invoking $\bar\beta=1/z$. For a finite record, carrier errors are negligible when $|\delta\Omega_m|t_2\ll1$.

Using Eq.~\eqref{eq:S1_Q} with $h=h_0$, the frequency can
also be expressed directly in terms of field detuning:
\begin{equation}
\label{eq:S5_packet_field_law}
f_{\mathrm{node}}(h_0)=\frac{|v_c|}{\pi}
\sqrt{\frac{2}{h_c}}\,(h_c-h_0)^{1/2}
+O\bigl((h_c-h_0)^{3/2}\bigr).
\end{equation}
{ For $v_c\ne0$, $\widetilde\beta_f=\bar\beta=1/2$. The slope $v_c$ is that of the \emph{charging} spectrum, not the initial critical dispersion; $f_{\mathrm{node}}\propto Q$ does not imply $z=1$.}
For the main-text parameters $\gamma=1$, $D=h_c=\sqrt2$,
and $h_1=5$, Eq.~\eqref{eq:S5_packet_velocity} gives
\begin{equation}
\label{eq:S5_packet_prefactor}
\begin{split}
v_c&=\frac{2(2+5\sqrt2)}{\sqrt{26+5\sqrt2}}
\simeq3.1547453,\\
\lim_{Q\to0^+}\frac{f_{\mathrm{node}}}{Q}
&=\frac{2+5\sqrt2}{\pi\sqrt{26+5\sqrt2}}
\simeq0.5020933.
\end{split}
\end{equation}
{ The endpoint bandwidth $\Omega_{p_+}-\Omega_{p_-}=v_cQ+\mathcal{O}(Q^3)$ confirms this prefactor without fitting. The continuum gives a sinc envelope, not a two-frequency beat; the asymptotics hold at fixed node index, not uniformly at arbitrarily late times.}

{ The full-trace envelope in main-text Fig.~2(b) instead follows from the complex amplitude (with $\overline w_D=\overline W_D/N$)}
\begin{equation}
\label{eq:S5_full_envelope}
\mathcal C_D(t)=\int_0^\pi\frac{dp}{2\pi}\,
K_pF_{0,p}e^{i\Omega_p t},\qquad
\left|\frac{W_D(t)-\overline W_D}{\overline W_D}\right|
\leq\frac{|\mathcal C_D(t)|}{\overline w_D}.
\end{equation}
{ The dashed bounds are $\pm|\mathcal C_D|/\overline w_D$. The left inset shows $B_Q(t)$; the right tests Eq.~\eqref{eq:S5_packet_law}. For $(\gamma,D,h_0,h_1)=(1,\sqrt2,1.4,5)$, Eq.~\eqref{eq:S5_packet_demodulation} gives $Q\simeq0.283794$, $t_1\simeq7.0617$, $t_2\simeq14.1039$, and $f_{\mathrm{node}}\simeq0.142002$. At finite $Q$, its zeros need not coincide with minima of $|\mathcal A_Q|$ or full-trace zeros. As $Q\to0$, $\Delta\overline w\propto Q$ vanishes while the required observation time grows as $Q^{-1}$; finite chains need $NQ\gg2\pi$. Full-trace oscillation counts alone do not measure soliton number.}

\subsection{Mean Storage Deficit}
\label{method:2D}
\label{subsec:S5B}

Time averaging Eq.~\eqref{eq:S5_packet_exact} at fixed field isolates the integrated weight of the blocked pocket, because the charging frequencies are nonzero:
\begin{equation}
\label{eq:S5_deficit}
\Delta\overline w
=\frac{1}{2\pi}\int_{p_0-q_F}^{p_0+q_F}K_p\,dp
=\frac{K_c}{2\pi}Q+\mathcal{O}(Q^3).
\end{equation}
Equation~\eqref{eq:pocket_expansion} with $L=K$ gives the leading correction explicitly,
\begin{equation}\label{eq:mean_deficit_correction}
\Delta\overline w=\frac{K_c Q}{2\pi}+\frac{Q^3}{2\pi}\left(\frac{\partial_p^2 K_c}{24}-\frac{h_c\partial_{h_0}K_c}{8}\right)+\mathcal{O}(Q^5).
\end{equation}
For the Ising--DM parameters $\gamma=1$, $D=h_c=\sqrt2$, $h_1=5$, $R_c^{(0)}=1$, $[R_c^{(1)}]^2=26+5\sqrt2$, and $K_c=25/(26+5\sqrt2)>0$. Combining with Eq.~\eqref{eq:S1_Q} gives
\begin{equation}\label{eq:mean_field_law}
\Delta\overline w=\frac{K_c}{\pi}\sqrt{\frac{2}{h_c}}(h_c-h_0)^{1/2}+\mathcal{O}((h_c-h_0)^{3/2}).
\end{equation}
{ The prefactor is protocol dependent, unlike $\widetilde\beta_W=1/2$. Referencing $\overline w_0(h_c)$ instead of $\overline w_0(h_0)$ adds a subleading analytic $\mathcal{O}(h_c-h_0)$ term, worsening finite-window scaling. The finite-time averaging correction is $-(2\pi)^{-1}\int_{p_-}^{p_+}K_p\sin(\Omega_pt_{\rm av})/(\Omega_pt_{\rm av})\,dp$, bounded in magnitude by $\Delta\overline w/(\Omega_{\min}t_{\rm av})$ for $\Omega_{\min}>0$. Thus a fixed relative averaging accuracy needs no critical divergence of $t_{\rm av}$.}

Equation~\eqref{eq:S5_deficit} gives Eq.~(6) of the main text. At finite temperature the sharp occupation interval is replaced by a thermal window, treated in Sec.~\ref{method:3A}.

{ Table~\ref{tab:readouts} summarizes the leading scaling, protocol requirements, and observation times of the three spatial readouts in the bulk DN--PT regime.}

\begin{table}[!htbp]
\caption{{Comparison of the three spatial readouts at the DN--PT edge.}}\label{tab:readouts}
\centering
{\small\setlength{\tabcolsep}{4pt}\renewcommand{\arraystretch}{1.18}
\begin{tabular*}{\linewidth}{@{\extracolsep{\fill}}lcll@{}}
\toprule
Readout & Leading law & Required condition & Time scale\\
\midrule
First-peak displacement & $|\Delta t_s|\propto Q$ & Isolated peak; nonzero prefactor & Finite ($t_s\to t_c$)\\
Node frequency & $f_{\mathrm{node}}\propto Q$ & $K_c>0$, $v_c\ne0$; pocket resolved & $\sim Q^{-1}$\\
Mean storage deficit & $\Delta\overline w\propto Q$ & $K_c>0$; $\Omega_{\min}>0$ & \mbox{Finite (fixed relative accuracy)}\\
\bottomrule
\end{tabular*}}
\end{table}

{ All three use the same-field reference; in a finite chain the continuum laws require $NQ\gg2\pi$. Although the first and third readouts need no diverging observation time, the vanishing shift or deficit requires increasing temporal or energy resolution.}

For the spatial fits in Fig.~2, the first-peak and mean-deficit scans use 40 logarithmically spaced detunings from $10^{-8}$ to $10^{-4}$, and the node-frequency scan uses 301 points from $10^{-5}$ to $10^{-2}$. The momentum integrals are split at the pocket endpoints and evaluated by Gauss--Legendre rules of orders 320 (first peak) and 384 (deficit and nodes), checked against 480 and 512, respectively. Peaks are located by roots of the time derivative with negative curvature; the demodulated zeros are located by bracketed root finding in rescaled time. All fits use the computed data, not the displayed subset. Fig.~S4 additionally shows the $D=2$ trace at $h_0=1.99$.

\clearpage
\section{\texorpdfstring{Readout of the Dynamical Critical Exponent $z$}{Readout of the Dynamical Critical Exponent z}}
\label{part:3}

{ We treat bulk and finite-size peak drifts, with physical parity projection for the periodic Ising--DM chain.}

\subsection{Thermal Scaling of the Storage Deficit}
\label{method:3A}
\label{sec:S3A}

\subsubsection*{Exact Thermal Charging Response and Universal Scaling}
\label{subsec:S6B}
For an initial Gibbs state with inverse temperature $\beta=1/T$, the two even levels carry opposite work. Their normalized Boltzmann difference replaces $F_{0,p}$ in Eq.~\eqref{eq:S5_timework}:
\begin{equation}\label{eq:thermal_population}
 F_{\beta,p}=\frac{\sinh(2\beta R_p^{(0)})}{\cosh(2\beta R_p^{(0)})+\cosh(2\beta D\sin p)}
 =1-n_F(\varepsilon_{-,p})-n_F(\varepsilon_{+,p}),
\end{equation}
where $\varepsilon_{\pm,p}=2(R_p^{(0)}\pm D\sin p)$ and $n_F(E)=(1+e^{\beta E})^{-1}$. The $D=0$ reference has $F_{\beta,p}^{(0)}=1-2n_F(2R_p^{(0)})$.
Thus the infinite-time reference subtraction is exactly, in
the thermodynamic free-fermion description,
\begin{equation}
\label{eq:S6_exact_difference}
\Delta\overline w_\beta
=\int_0^\pi\frac{dp}{2\pi}\,K_p
\left[n_F(\varepsilon_{-,p})+n_F(\varepsilon_{+,p})
      -2n_F(2R_p^{(0)})\right],
\end{equation}
with $\Delta\overline w_\beta=(\overline W_{\beta,0}
-\overline W_{\beta,D})/N$ and $K_p$ as in
Eq.~\eqref{eq:S5_kernel}. Near the nonendpoint boundary,
$\varepsilon_{+,p}$ and $2R_p^{(0)}$ remain gapped at $p_0$.
Their low-temperature contributions do not affect the singular
soft-edge term. For a smooth nonzero critical kernel $K_c$ at an isolated one-dimensional edge $\varepsilon(q)=c|q|^z+u\Delta h+o(|q|^z,\Delta h)$, where $\Delta h$ is positive on the gapped side, set $x=u\Delta h/T$. The soft contribution is
\begin{equation}\label{eq:general_thermal}
\Delta\overline w_{\rm s}\simeq\frac{K_c}{2\pi}\int_{-\infty}^{\infty}\frac{dq}{1+\exp(c|q|^z/T+x)}.
\end{equation}
With $y=c|q|^z/T$, the two half-lines give
\begin{align}\label{eq:general_polylog}
\Delta\overline w_{\rm s}&=T^{1/z}\mathcal F_z(x),\notag\\
\mathcal F_z(x)&=\frac{K_c\Gamma(1+1/z)}{\pi c^{1/z}}\Phi_{1/z}(-x).
\end{align}
The function $\Phi$ was defined in Eq.~\eqref{eq:S2_phi_def}. These are Eqs.~(7) and (8) of the main text. At $x=0$ the power is $T^{1/z}$; its field derivative is $uT^{1/z-1}\mathcal F_z'(0)$ and is singular for $z>1$. The continuum thermal window requires $N(T/c)^{1/z}\gg1$. For the quadratic edge, $\mu=u(h_c-h_0)$ and $X=\mu/T=-x$, so Eq.~\eqref{eq:general_polylog} reduces to
\begin{equation}\label{eq:S6_storage_phi}
\Delta\overline w_{\rm s}\simeq\frac{K_c}{2\pi}\sqrt{\frac{\pi T}{c}}\Phi_{1/2}(X).
\end{equation}
\subsubsection*{{Leading Corrections to Thermal Scaling}}
\begin{figure}[!htbp]
\centering
\hypertarget{smfig:S5}{}
\SMFigureGraphic[0.50\linewidth]{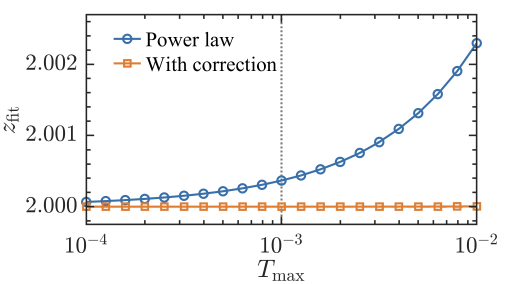}
\caption{{Fit-window stability of the critical-field storage readout at the quadratic DN--PT edge. The lower cutoff is $T_{\min}=10^{-6}$; each fit uses 81 logarithmic temperatures up to $T_{\max}$. Circles: pure power laws; squares: fits with the leading correction. Dashed and dotted lines: $z=2$ and the main-text cutoff, respectively.}}
\label{fig:S5}
\end{figure}

{ At criticality, consider an analytic isolated edge at a nonendpoint soft momentum, with even integer $z$. Write $\varepsilon(q)=cq^z+d_{z+1}q^{z+1}+d_{z+2}q^{z+2}+\cdots$ and $K(q)=K_c+K_1q+K_2q^2+\cdots$. Rescale $q=(T/c)^{1/z}y$ in the soft integral of Eq.~\eqref{eq:general_thermal}, retaining the momentum dependence of the dispersion and kernel. Terms of relative order $T^{1/z}$ are odd in $y$ and integrate to zero. The quadratic kernel term, the next even dispersion term, and products of the odd corrections contribute at relative order $T^{2/z}$. With a smooth nonzero $K_c$ and a gapped regular reference, the expansion gives $\Delta\overline w_{\rm s}=A T^{1/z}[1+aT^{2/z}+\mathcal{O}(T^{4/z})]$, up to exponentially small gapped contributions. Accordingly, we fit the full-lattice deficit to $\ln\Delta\overline w=C+z_{\rm fit}^{-1}\ln T+aT^{2/z_{\rm fit}}$, with $C,a,1/z_{\rm fit}$ all free. This logarithmic form is a leading-order expansion, not an exact expression at higher temperatures.

For the quadratic DN--PT edge, the leading relative correction is linear in $T$. Main-text Fig.~3(a) uses 81 logarithmically spaced temperatures over $10^{-6}\le T\le10^{-2}$, with the fit restricted to $10^{-6}\le T\le10^{-3}$ (61 points). The corrected fit gives $1/z_{\rm fit}\simeq0.500000$, or $z_{\rm fit}\simeq2.0000$, compared with $2.0004$ from a pure power law. \SMFigureRef{S5} tests the fit-window stability by varying $T_{\max}$ from $10^{-4}$ to $10^{-2}$ at fixed $T_{\min}=10^{-6}$ (81 logarithmic samples per window). The corrected exponent is stable throughout this scan. The extension to the quartic edge is discussed in Sec.~\ref{method:4D}.

The exact reference subtraction uses segmented 128-point Gauss--Legendre quadrature on $[0,\pi]$, splitting at offsets $(T/c)^{1/z}$ times $0,\pm1,\pm2,\pm4,\pm8,\pm16,\pm32$ from the soft momentum. The critical-field and collapse data agree with 256-point quadrature to relative accuracy $3\times10^{-15}$. The quadratic-edge collapse in main-text Fig.~3(b) uses 31 equally spaced $x\in[-3,5]$ and $T=(10^{-4},10^{-3},10^{-2})$. The normalized ordinate is $\pi c^{1/z}\Delta\overline w_\beta/(K_c T^{1/z})$, with leading function $\Gamma(1+1/z)\Phi_{1/z}(-x)$. The maximum relative deviation at the highest temperature is $11.1\%$ and decreases on cooling.}

\FloatBarrier

\subsubsection*{Thermal Wavevector and Spatial Correlations}
\label{subsec:S6A}
For the exact lattice calculation of {\SMFigureRef{S6}}, set $t_\pm(k)=\tanh[(R_k\pm D\sin k)/T]$, $f_k=(t_++t_-)/2$, and use $R_k$ at $h_0$. The normal occupation and anomalous Fourier coefficient are
\begin{align}\label{eq:finite_thermal_green}
n_k&=\tfrac12-\frac{h_0-\cos k}{2R_k}f_k+\tfrac14(t_+-t_-),\notag\\
g_k&=\frac{i\gamma\sin k}{2R_k}f_k.
\end{align}
Fourier transforming $n_k,g_k$ with $e^{ikr}$ gives $G(r),\mathcal F(r)$, respectively, and the same Wick identity as in Sec.~\ref{method:1C}. At $T=0$, the hyperbolic tangents are replaced by signs. The numerical pole wavevector is obtained independently by solving $R_k-D\sin k=\pm i\pi T/2$ in complex momentum: after squaring, $\zeta=e^{ik}$ reduces each condition to a quartic polynomial. Roots in the upper half-plane on the soft branch nearest the real axis determine the difference of real momenta. This procedure does not use the low-energy pole formula as numerical input.

{ We obtain the thermal correlation scale from Fermi-function poles near the ordinary chiral LL--PM boundary ($D>\gamma>0$). With $p=p_0+q$, the isolated soft branch is}
\begin{equation}
\label{eq:S6_soft_edge}
\varepsilon_-(p)\simeq cq^2-\mu,\qquad
\mu=u(h_c-h_0),
\end{equation}
where $u=2\varrho/D$ and $c=\varrho h_c/D$. The chiral LL side has
$\mu>0$; the PM side has $\mu<0$. The scaling regime is
$T,|\mu|\ll1$ with $X=\mu/T$ fixed, and only the singular
contribution from the isolated soft edge is retained.

\emph{Complex-momentum definition of the thermal wavevector.---}
The soft-mode part of a normal fermionic correlation is a Fourier
transform of the smooth Fermi occupation,
$G_{\mathrm{s}}(r)\propto e^{ip_0r}\int_{-\infty}^{\infty}
 dq\,e^{iqr}n_F(cq^2-\mu)$, where
$n_F(E)=(1+e^{E/T})^{-1}$. For large positive $r$, the integral
is controlled by the singularities reached when the momentum
contour is continued into the upper complex plane. The Fermi
function has poles at $E=i(2n+1)\pi T$, so the nearest soft
singularities satisfy
\begin{equation}
\label{eq:S6_poles}
cq^2-\mu=\pm i\pi T,\qquad
q_*=\sqrt{\frac{\mu+i\pi T}{c}}=q_R+iq_I,
\end{equation}
with $q_R,q_I>0$. The two poles in the upper half-plane are
$q_*$ and $-q_*^*$, giving a long-distance factor
$e^{-q_Ir}$ with oscillatory momenta $p_0\pm q_R$.
The wavevector in the connected longitudinal spin correlation
arises from the momentum difference of these components.
As at $T=0$, the common carrier $p_0$ cancels in the soft
contribution to the Wick contractions. Hence the band-edge-controlled
oscillatory component has wavevector $Q_T=2q_R$ and decays with
the corresponding density-correlation thermal length
$\xi_T=(2q_I)^{-1}$:
\begin{equation}
\label{eq:S6_Q_xi}
Q_T =2\operatorname{Re}\sqrt{\frac{\mu+i\pi T}{c}} =\sqrt{\frac{2}{c}\left(\sqrt{\mu^2+\pi^2T^2}+\mu\right)},\quad \xi_T^{-1} =2\operatorname{Im}\sqrt{\frac{\mu+i\pi T}{c}} =\sqrt{\frac{2}{c}\left(\sqrt{\mu^2+\pi^2T^2}-\mu\right)}.
\end{equation}

The finite-distance comparison in {\SMFigurePanelRef{S6}{b}} uses the
Matsubara-pole sum of the same quadratic soft branch. For
$T>0$, let $q_n=\sqrt{[\mu+i(2n+1)\pi T]/c}$ with
$\operatorname{Im}q_n>0$. Each pole has residue $-T/(2cq_n)$, with the opposite real-momentum partner $-q_n^*$. Summing their residues for $r>0$ gives
\begin{equation}
\label{eq:S6_matsubara}
\mathcal I_M(r;T,\mu) =\frac{T}{c}\sum_{n=0}^{M-1} \operatorname{Im}\!\left[\frac{e^{iq_n r}}{q_n}\right],\qquad C_{\mathrm{soft},M}^{zz}(r,T) =-4\left(\frac{\varrho}{D}\right)^2 \bigl[\mathcal I_M(r;T,\mu)\bigr]^2.
\end{equation}
The expression uses constant critical coherence factors and is not the full-lattice Wick contraction. The plotted
truncation is $M=120$ and is checked against $M=240$.

{ Thus $Q_T$ is a thermal correlation wavevector, not a literal occupied-pocket width.}

The limiting forms make this distinction explicit. On the chiral LL
side at fixed $\mu>0$, taking $T\to0^+$ gives
$Q_T\to2\sqrt{\mu/c}$, which agrees to leading order in
detuning with the exact zero-temperature pocket width
$Q=2\arccos(h_0/h_c)$ from Sec.~\ref{sec:S1C}.
At the quantum critical field, $Q_T=\sqrt{2\pi T/c}$ and
$\xi_T=\sqrt{c/(2\pi T)}$. On the gapped PM side, at
fixed small $\mu<0$, the soft-edge expression instead gives
$Q_T\sim\pi T/\sqrt{c|\mu|}\to0$. This thermally induced
oscillatory scale does not imply a true occupied pocket or a
finite-temperature phase transition.

\subsubsection*{Connection Between Storage and Correlations}
Both Eq.~\eqref{eq:S6_Q_xi} and
Eq.~\eqref{eq:S6_storage_phi} are governed by the same variable
$X=\mu/T$, but they are not the same function of $X$.
Eliminating the common factor $\sqrt{T/c}$ gives the
finite-temperature connection used in the main text,
\begin{equation}
\label{eq:S6_wavevector_storage}
\Delta\overline w_{\rm s}
\simeq\frac{K_c}{2\pi}Q_T\,\mathcal R(x),\qquad
\mathcal R(x)=\frac{\sqrt\pi\,\Phi_{1/2}(-x)}
{2\operatorname{Re}\sqrt{-x+i\pi}},\qquad x=-X.
\end{equation}
{ The crossover function $\mathcal R$ relates two distinct thermal widths; Eq.~\eqref{eq:S6_wavevector_storage} holds for the leading \emph{singular} deficit, not arbitrary full-lattice storage.}

The correspondence can be checked in three regimes. For $X\gg1$
(on the chiral LL side), the Sommerfeld expansion and the complex square
root give
\begin{align}
\label{eq:S6_lowT_expansions}
\Delta\overline w_{\rm s}
&\simeq\frac{K_c}{2\pi}\,2\sqrt{\frac{\mu}{c}}
\left[1-\frac{\pi^2}{24X^2}+\mathcal{O}(X^{-4})\right],\\
Q_T&=2\sqrt{\frac{\mu}{c}}
\left[1+\frac{\pi^2}{8X^2}+\mathcal{O}(X^{-4})\right],\notag\\
\mathcal R(-X)&=1-\frac{\pi^2}{6X^2}+\mathcal{O}(X^{-4}).\notag
\end{align}
The distinct signs of the thermal corrections explain why the
zero-temperature proportionality is not exact at $T>0$.
At $X=0$, $\Phi_{1/2}(0)=\eta(1/2)$, so
$\mathcal R(0)=\eta(1/2)/\sqrt2\simeq0.427728$.
Here $Q_T$ and $\Delta\overline w_{\rm s}$
are both proportional to $T^{1/2}$, but their ratio remains
substantially different from its zero-temperature value.
For $X\ll-1$ on the PM side, the storage deficit is thermally
activated, $\Delta\overline w_{\rm s}
\propto T^{1/2}e^X$, whereas the soft correlation scale has
$Q_T\sim\pi T/\sqrt{c|\mu|}$ and
$\mathcal R(-X)\sim\sqrt{|X|/\pi}\,e^X$.
Thus, a finite-$T$ oscillation on the PM side does not signal a ground-state pocket.

\begin{figure}[t]
\centering
\hypertarget{smfig:S6}{}
\SMFigureGraphic[0.50\linewidth]{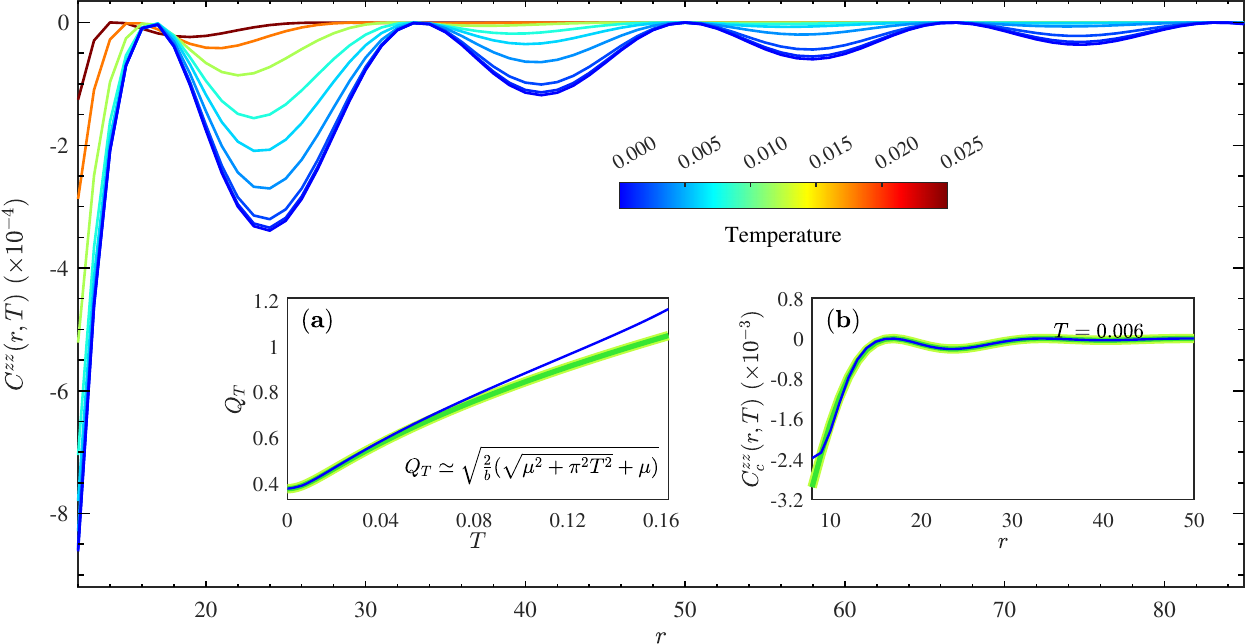}
\caption{Thermal correlations $C_c^{zz}(r,T)$ at $J=\gamma=1$,
$D=h_c=\sqrt2$, and $h_0=h_c-0.025$.
Main panel: full-lattice Wick contractions on a $2^{18}$-point grid for
$T=0,0.001,0.002,0.004,0.006,0.008,0.012,0.018,0.025$.
Inset (a): thermal wavevector $Q_T$ from full-lattice poles (blue) and
Eq.~\eqref{eq:S6_Q_xi} (green), with a $10\%$ relative-deviation cutoff.
Inset (b): full Wick correlation (blue) and the $M=120$ Matsubara result (green)
at $T=0.006$; the distance cutoff uses a $10\%$ relative $L^2$ error of the unscaled correlation.}
\label{fig:S6}
\end{figure}

The correlation comparison appears in {\SMFigureRef{S6}}; Eq.~\eqref{eq:S6_wavevector_storage} gives Eq.~(9) of the main text with $X=-x$.

\subsection{Thermodynamic-Limit Peak Drift}
\label{method:3B}
\label{sec:S3B}

Let $Y_\infty(\beta)=\beta\Delta h_\beta$, with the peak displacement positive towards the gapped side. From Eq.~\eqref{eq:general_polylog}, the activated tail at $\beta u\Delta h\gg1$ is
\begin{equation}\label{eq:general_activated}
\Delta\overline w_{\rm s}\simeq C_z\beta^{-1/z}e^{-\beta u\Delta h},\qquad C_z=\frac{K_c\Gamma(1+1/z)}{\pi c^{1/z}}.
\end{equation}
The total mean storage is $\overline w=\overline w_{\rm reg}-\Delta\overline w_{\rm s}$, where the regular background slope is $-\Lambda_{\rm bg}=\partial_{\Delta h}\overline w_{\rm reg}|_{0,0}<0$. Differentiation at fixed $\beta$ gives $\partial_{\Delta h}\overline w\simeq-\Lambda_{\rm bg}+uC_z\beta^{1-1/z}e^{-\beta u\Delta h}$. Setting this to zero yields
\begin{align}\label{eq:general_peak}
\Lambda_{\rm bg}&\simeq uC_z\beta^{1-1/z}e^{-\beta u\Delta h_\beta},\notag\\
Y_\infty(\beta)&=\frac{1-1/z}{u}\ln\beta+\frac{1}{u}\ln\frac{uC_z}{\Lambda_{\rm bg}}+o(1).
\end{align}
For $z>1$, the solution has $\beta u\Delta h_\beta\to\infty$ and $\Delta h_\beta\to0$; the leading curvature is $-u\beta\Lambda_{\rm bg}<0$. This gives Eq.~(10) of the main text. Smooth detuning dependence of $K_c,c,u$ changes the result only at subleading order, since $\Delta h_\beta=\mathcal{O}(\ln\beta/\beta)$.

For the DN--PT edge, $\Delta h=h_0-h_c$ and $C_2=K_c/(2\sqrt{\pi c})$. { The $D=0$ reference is gapped near $h_c>1$. Differentiating its zero-temperature mean $\overline w_0(h_0,0)=\int_0^\pi K_p\,dp/(2\pi)$ at fixed $h_1$ yields $\Lambda_{\mathrm{bg}}=-\partial_{h_0}\overline w_0|_{h_c}$:}
\begin{equation}
\label{eq:S7_background_slope}
\Lambda_{\mathrm{bg}}
=\frac{1}{2\pi}\int_0^\pi\!dp\,K_p\bigg[
\frac{h_c-\cos p}{[R_p^{(0)}]^{2}}+
\frac{2(h_c+h_1-\cos p)}{[R_p^{(1)}]^{2}}
\bigg]_{h_0=h_c}.
\end{equation}
For $h_1=5$ the slope $\Lambda_{\mathrm{bg}}>0$, opposing recovery of the soft-mode charging weight on the PM side.

Substitution into Eq.~\eqref{eq:general_peak} yields
\begin{equation}\label{eq:S7_log_drift}
 uY_\infty=\tfrac12\ln\beta-B_\infty+o(1),\qquad
 B_\infty=\ln\frac{2\sqrt{\pi c}\Lambda_{\rm bg}}{uK_c}.
\end{equation}
At $D=\sqrt2$, $u=\sqrt2$, $c=1$, this is the inset asymptote in Fig.~4(a) and Appendix B. For the high-field curve in Fig.~4(a), expand $R_p^{(0)}=h_0[1+\mathcal{O}(h_0^{-1})]$ and $R_p^{(1)}=(h_0+h_1)[1+\mathcal{O}((h_0+h_1)^{-1})]$. The occupation factor tends to unity at fixed $T$, and $\int_0^\pi\sin^2p\,dp=\pi/2$ gives
\begin{equation}\label{eq:highfield}
\overline w_D\simeq\frac{h_1^2}{2h_0(h_0+h_1)^2}.
\end{equation}
An error $\delta h_c$ in the critical field changes $Y_\infty$ by $\mp\beta\delta h_c$ according to the detuning convention, and contaminates the fitted local slope by the same leading magnitude. The method eliminates calibration of $u$, not the need for an accurate $h_c$.

\begin{figure}[t]
\centering
\hypertarget{smfig:S7}{}
\SMFigureGraphic[0.80\linewidth]{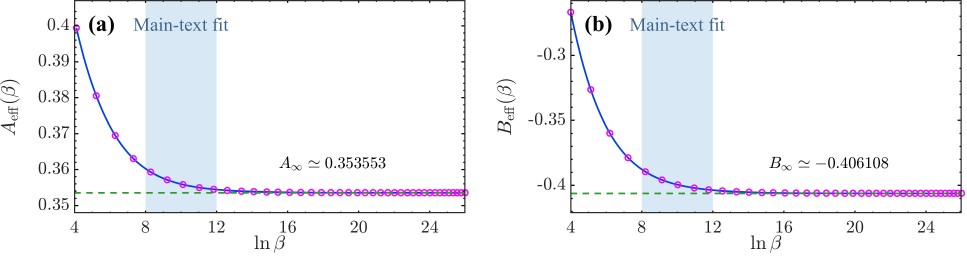}
\caption{{ Thermal peak-drift convergence at $\gamma=1$, $D=h_c=\sqrt2$, and $h_1=5$. (a) $A_{\mathrm{eff}}=dY_\infty/d\ln\beta$ versus $A_\infty=1/(2\sqrt2)$. (b) $B_{\mathrm{eff}}$ [Eq.~\eqref{eq:S7_convergence_diagnostic}] versus $B_\infty\simeq-0.406108$. The 521-point scan covers $4\le\ln\beta\le26$; the shaded window $8\le\ln\beta\le12$ is used in the main text.}}
\label{fig:S7}
\end{figure}

For numerical validation, we monitor the offset estimator alongside the local slope:
\begin{equation}
\label{eq:S7_convergence_diagnostic}
B_{\mathrm{eff}}(\beta)\equiv\frac12\ln\beta-u\beta\Delta h_\beta\longrightarrow B_\infty.
\end{equation}
Its convergence tests the intercept in Eq.~\eqref{eq:S7_log_drift}, not merely the apparent linearity of $Y_\infty$ versus $\ln\beta$. { The updated scan in \SMFigureRef{S7} uses a three-point derivative on a uniform $\ln\beta$ grid. The main-text fit uses 81 points over $8\le\ln\beta\le12$, giving $A_\infty\simeq0.356205$; the lower-temperature window $18\le\ln\beta\le24$ gives $0.353565$.} { Table~\ref{tab:slopes} summarizes the fitted $A_\infty$ and its theoretical value together with the finite-size results below.}

\subsection{Finite-Size Peak Drift and the Slope Ratio}
\label{method:3C}
\label{sec:S3C}

For finite periodic spin chains, Jordan--Wigner fermions must be projected onto the physical parity sectors~\cite{SMLieb1961}. This projection determines the lowest accessible soft level and therefore the finite-size peak drift.

\subsubsection*{Physical Parity Sectors and Exact Charging Trace}
\label{subsec:S8A}
For the convention $\sigma_j^z=1-2c_j^\dagger c_j$, the conserved
fermion parity is $\mathcal P=(-1)^{\sum_j c_j^\dagger c_j}$.
{ Periodic spin boundaries impose $c_{N+1}=-\mathcal P c_1$. The momentum grids for fermionic antiperiodic and periodic boundary conditions (APBC and PBC) are}
\begin{align}
\label{eq:S8_grids}
\mathcal K_+&=\{(2j+1)\pi/N:\ j=0,\ldots,N-1\}
 &&(\mathcal P=+1,\ \mathrm{APBC}),\notag\\
\mathcal K_-&=\{2j\pi/N:\ j=0,\ldots,N-1\}
 &&(\mathcal P=-1,\ \mathrm{PBC}).
\end{align}
{ The sectors require even and odd parity, respectively, with unpaired PBC modes $k=0,\pi$ included in the partition sum.}

Let $\mathcal H_\eta^{(0)}$ be the fermionic representation of the initial
Hamiltonian on $\mathcal K_\eta$ ($\eta=\pm1$), and define
$\Pi_\eta=(1+\eta\mathcal P)/2$. The full \emph{spin-chain} Gibbs
state is a direct sum of its two allowed sectors, with
\begin{equation}
\label{eq:S8_projected_partition}
Z_\eta=\operatorname{Tr}_{\mathcal K_\eta}
\bigl(\Pi_\eta e^{-\beta \mathcal H_\eta^{(0)}}\bigr),\qquad
Z_N=Z_++Z_-,\qquad w_\eta=Z_\eta/Z_N.
\end{equation}
The weights $w_+$ and $w_-$ are determined by the \emph{projected}
partition functions; averaging two separately normalized sector
answers with weight $1/2$ is in general incorrect.

For a paired momentum $0<p<\pi$, the even and odd local subspaces
have initial-state partition sums
$z_{e,p}=2\cosh(2\beta R_p^{(0)})$ and
$z_{o,p}=2\cosh(2\beta D\sin p)$, respectively. For each unpaired
PBC mode $k=0,\pi$, their counterparts are
$z_{e,k}=e^{\beta(h_0-\cos k)}$ and
$z_{o,k}=e^{-\beta(h_0-\cos k)}$.
Writing $\mathcal B_\eta$ for all paired blocks and, where present,
the two unpaired modes, exact parity projection gives
\begin{equation}
\label{eq:S8_parity_product}
Z_\eta=\frac12\left[
\prod_{b\in\mathcal B_\eta}(z_{e,b}+z_{o,b})
+\eta\prod_{b\in\mathcal B_\eta}(z_{e,b}-z_{o,b})\right].
\end{equation}
For a sequence of blocks with parity-resolved weights $(E,O)$, addition of a block updates $(E,O)\mapsto(Ez_e+Oz_o,Ez_o+Oz_e)$, starting from $(1,0)$. Common rescaling or log-sum-exp arithmetic preserves relative weights without overflow. Prefix and suffix recursions compute the complementary partition sums used below. At low $T$, parity-resolved recursions avoid subtracting nearly equal, exponentially large products.

The quench $\mathcal H_\eta^{(0)}\to \mathcal H_\eta^{(1)}\to \mathcal H_\eta^{(0)}$ preserves
$\mathcal P$. Each even local pair contributes the charging kernel
$K_p$ of Eq.~\eqref{eq:S5_kernel}, while a singly occupied odd pair
is inert. Denote by $Z_{\eta}^{(\setminus p)}$ the partition sum of
\emph{all remaining blocks} in $\mathcal K_\eta$ constrained to
parity $\eta$. Since an active pair has even local parity, the
exact long-time-averaged storage per spin for the physical Gibbs
state is
\begin{equation}
\label{eq:S8_exact_finite_work}
\overline w_N(h_0,\beta)=\frac{1}{N Z_N}
\sum_{\eta=\pm1}\ \sum_{p\in\mathcal K_\eta^+}
K_p\,2\sinh(2\beta R_p^{(0)})\,Z_{\eta}^{(\setminus p)}.
\end{equation}
Here $\mathcal K_\eta^+$ contains the paired positive momenta. The factor $2\sinh(2\beta R_p^{(0)})$ is the even-state Boltzmann-weight difference, while $Z_\eta^{(\setminus p)}$ enforces the remaining global-parity constraint, including the unpaired PBC modes.

\subsubsection*{General Nonresonant Scaling}
Suppose the leading accessible soft levels have weight $K_c/N$, activation coefficient $u_N>0$, and momenta $q_\ell=(2\pi/N)(\ell+a)$ with fixed $a\notin\mathbb Z$. Let $\alpha=\beta/N^z$ and
\begin{equation}\label{eq:general_shell}
 S_z(\alpha)=\sum_{\ell\in\mathbb Z}e^{-c(2\pi)^z\alpha|\ell+a|^z}.
\end{equation}
The discrete soft deficit is $K_c S_z(\alpha)e^{-u_NY_N}/N$ to leading order in the dilute activated regime. With a single-soft-particle activation channel, or a more general channel with the same $1/N$ weight and a finite shell factor, the leading stationarity equation is $\Lambda_{\rm bg}\simeq u_NK_c\beta S_z(\alpha)e^{-u_NY_N}/N$. Hence
\begin{equation}\label{eq:general_finite}
 u_NY_N=(z-1)\ln N+\ln[ u_NK_c\alpha S_z(\alpha)/\Lambda_{\rm bg}]+o(1).
\end{equation}
The continuum limit of the sum gives $S_z\sim\Gamma(1+1/z)\alpha^{-1/z}/(\pi c^{1/z})$ as $\alpha\to0^+$, and the nonzero nearest gap gives exponential suppression as $\alpha\to\infty$. For $z>1$, $\alpha S_z$ is positive and has a finite interior maximum. If the relevant maximizing branch remains in this scaling regime (with convergence uniform near its finite optimum), maximizing over $\alpha$ gives $A_N=(z-1)/u_N$; combined with Eq.~\eqref{eq:general_peak},
\begin{equation}\label{eq:general_ratio}
\frac{A_N}{A_\infty}=z\frac{u}{u_N}.
\end{equation}
{ The conditional result reproduces main-text Eqs.~(11) and (12) and Appendix B. If the leading channel requires $m$ soft excitations with additive field costs, $u_N=mu$ and the ratio is $z/m$, provided the other scaling assumptions hold.

\noindent\textbf{Conditions for the slope-ratio readout.} The result $A_N/A_\infty=z$ requires (i) an isolated, linearly detuned one-dimensional soft edge with $z>1$; (ii) nonzero smooth charging weight and an opposing regular background slope supporting a stable local maximum; (iii) a nonresonant finite-size cutoff with soft energies of order $N^{-z}$ and leading weight of order $1/N$; and (iv) a common nonzero activation coefficient $u_N=u$. The optimizing branch must remain in the scaling regime with a finite interior shell optimum and uniform convergence near it. These conditions delimit the result; pinned zero modes or different activation channels require separate treatment.}

\subsubsection*{Nonresonant Soft Levels and Thermal Optimization}
\label{subsec:S8B}
We now specialize to the Ising--DM parameters of main-text Fig.~4:
$\gamma=1$, $D=\sqrt2$, $h_c=\sqrt2$, and $h_1=5$. In the positive
paired-momentum notation, the soft point is $p_0=\pi/4$,
while Eq.~\eqref{eq:S1_low_energy} gives
$\varepsilon_-(p)\simeq u(h_0-h_c)+c(p-p_0)^2$, with
$u=\sqrt2$ and $c=1$. We select the same sequence as in the main
text, $N=8m+2$. Because $Np_0/(2\pi)=m+1/4$, neither
$\mathcal K_+$ nor $\mathcal K_-$ contains the soft momentum,
and their nearest points both satisfy
$|p-p_0|=\pi/(2N)$. Thus the lowest single-pair energy cost in
the odd PBC sector is
\begin{equation}
\label{eq:S8_finite_gap}
\Delta_N=\frac{c\pi^2}{4N^2}+\mathcal{O}(N^{-3}),\qquad
\varepsilon_-(p,h_0)\simeq u(h_0-h_c)+c(p-p_0)^2.
\end{equation}
{ Equal grid distances do not imply equivalent parity sectors: one odd pair is allowed in PBC, whereas even APBC needs an even number. The unpaired PBC modes remain in the projection. For $N=8m$, a PBC zero mode at $p_0$ removes the nonresonant cutoff, invalidating this optimization argument.}

\begin{figure}[t]
\centering
\hypertarget{smfig:S8}{}
\SMFigureGraphic[0.80\linewidth]{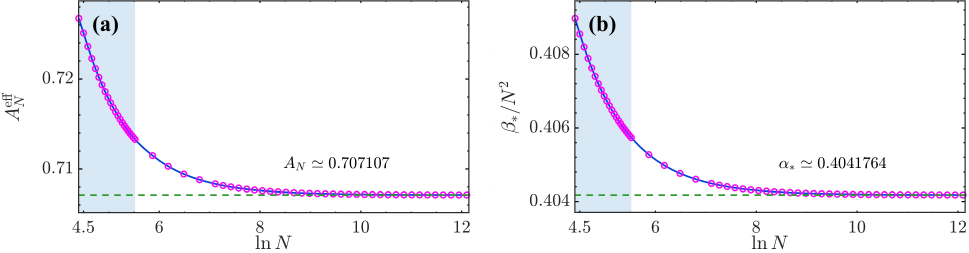}
\caption{{ Finite-size convergence of the parity-projected periodic Ising--DM chain ($\gamma=1$, $D=\sqrt2$, $h_1=5$; $N=8m+2$, $82\le N\le180002$). (a) Five-point local slope $A_N^{\mathrm{eff}}$ versus $A_N=1/\sqrt2$. (b) Independently optimized $\beta_*/N^2$ versus the shell optimum $\alpha_*\simeq0.4041764$. Shading: main-text fit sizes $82\le N\le250$.}}
\label{fig:S8}
\end{figure}

Write $\delta h=h_0-h_c>0$ and
$Y_N(\beta)=\beta\delta h_{\beta,N}$, where
$\delta h_{\beta,N}$ is the position of the nearby local storage
maximum relative to $h_c$. Close to this peak, the leading
thermally accessible blocked states have one odd pair in the
physical PBC sector. Their energies are
$u\delta h+c(p-p_0)^2$ to leading order. In the scaling window
$\beta=\alpha N^2$, $\alpha>0$ fixed, the sum over these states
can be written as
\begin{equation}
\label{eq:S8_shell_function}
\mathcal S(\alpha)=\sum_{\ell\in\mathbb Z}
\exp\!\left[-4\pi^2 c\alpha
\left(\ell-\frac14\right)^2\right].
\end{equation}
The unprojected even vacua of the two grids differ in energy only by exponentially small Fourier-sum corrections: near $h_c>1$, $R_p^{(0)}$ is analytic in a strip about the real axis. At $\beta=\mathcal{O}(N^2)$ these differences are negligible in their Boltzmann ratio; the unpaired PBC modes have finite excitation energies. Thus the lowest physical PBC-odd states indeed contribute a single soft odd pair rather than requiring two. The leading per-spin deficit is consequently $K_cN^{-1}e^{-uY_N}\mathcal S(\alpha)$. At the peak, $e^{-uY_N}=\mathcal{O}(N^{-1})$ for fixed $\alpha$, so sectors with two or more odd pairs are subleading. Application of Eq.~\eqref{eq:general_finite} with $z=2$, $u_N=u$, and the offset $a=-1/4$ gives $A_N=1/\sqrt2$ and $A_N/A_\infty=2$. { Maximizing the complete $\alpha\mathcal S(\alpha)$ yields $\alpha_*^{(2)}\simeq0.4041764$. The independently optimized $\beta_*/N^2$ approaches $0.4041764$ [\SMFigurePanelRef{S8}{b}], as summarized in Table~\ref{tab:slopes}.}

For each $N$ the peak is computed from Eq.~\eqref{eq:S8_exact_finite_work}, with independent temperature optimization and no boundary maximum accepted. The projected recursion is checked by explicit state enumeration for $N=6,8$ at $\beta=0.7,3$. Local slopes use five-point quadratic regression.

{ The elevated-temperature main-text fit uses all 22 sizes $N=82,90,\ldots,250$. The full parity-projected trace is evaluated using even and odd Boltzmann weights relative to each sector's even vacuum. At $N<130$ the vacuum-energy difference and its derivative are retained in extended precision; for larger sizes their exponentially small values are neglected. At fixed $N$ we solve the storage stationarity condition on the gapped side and optimize $Y_N$ over 72 logarithmically spaced inverse temperatures in $4\le\ln\beta\le23$, followed by bounded refinement. Repeating the search with 144 temperatures changes $Y_{N,\max}$ by less than $10^{-12}$; the stationary point is unique on $0\le Y_N\le80$ and has negative curvature at the optimum and at $0.8\beta_*,1.2\beta_*$. The optimal temperatures span $3.94\times10^{-5}\lesssim T_*\lesssim3.64\times10^{-4}$. No $N^2$ dependence is imposed. With the continuum fit of Sec.~\ref{method:3B}, $A_N\simeq0.718215$ and $A_\infty\simeq0.356205$ yield $z_{\rm QB}\simeq2.0163$ (Table~\ref{tab:slopes}).

The convergence scan of \SMFigureRef{S8} extends the 22 sizes by 43 approximately logarithmically spaced sizes up to $180002$, all with $N=8m+2$. The additional sizes use 48 trial inverse temperatures and bounded refinement; the absolute search interval is enlarged to contain the interior optimum. For $N>4096$ and $\beta\ge10^4$, only the thermal weights within $|p-p_0|<\max(24/\sqrt\beta,24\pi/N)$ are needed; the analytic regular background is integrated with 128-point quadrature. The full discrete trace at $N=4986,20298,180002$ confirms the peak locations to within $5\times10^{-12}$ in $Y_N$. The low-temperature and large-size fits ($18\le\ln\beta\le24$, $898\le N\le17362$) give $A_\infty\simeq0.353565$, $A_N\simeq0.707581$, and $z_{\rm QB}\simeq2.0013$, independently demonstrating convergence beyond the main-text window.}

\clearpage
\section{\texorpdfstring{Beyond DN--PT Criticality: A Quartic Band Edge}{Beyond DN--PT Criticality: A Quartic Band Edge}}
\label{part:4}\label{sec:S4}
{ We test the readout at an isolated quartic edge using independent spectral and correlation benchmarks.}

\subsection{Quartic Dispersion and Fermi-Pocket Formation}
\label{method:4A}\label{subsec:S9A}
We consider an extended XY model with DM and three-site chiral interactions~\cite{SMGottlieb1999,SMKrokhmalskii2008,SMCao2024}:
\begin{equation}
\label{eq:S9_model}
\mathcal H_{\rm ext}(h)=-\tfrac12\sum_j\bigl[
\tfrac{1+\gamma}{2}\sigma_j^x\sigma_{j+1}^x
+\tfrac{1-\gamma}{2}\sigma_j^y\sigma_{j+1}^y
+h\sigma_j^z
+D(\sigma_j^x\sigma_{j+1}^y-\sigma_j^y\sigma_{j+1}^x)
+F\sigma_j^z(\sigma_{j-1}^x\sigma_{j+1}^y-\sigma_{j-1}^y\sigma_{j+1}^x)\bigr].
\end{equation}
The overall normalization and field convention follow Ref.~\cite{SMCao2024} and differ from Eq.~\eqref{eq:S1_model}. Jordan--Wigner fermionization gives $\varepsilon_\pm(k)=R_k\pm B_k$, with $R_k=\sqrt{(h+\cos k)^2+\gamma^2\sin^2k}$ and $B_k=\sin k(2D-F\cos k)$. The odd term changes occupations but not Bogoliubov rotations.

Within this published Hamiltonian family, we identify the
fine-tuned parameter set $D=2/5$, $F=4/5$, $\gamma=1/5$, and
$h_c=-4/5$. The lower signed branch touches zero at
$k_c=\pi/3$. Direct substitution yields the
exact lattice identity
\begin{equation}
\label{eq:S9_quartic_identity}
R_k^2-B_k^2=\frac{16}{25}\left(\cos k-\frac12\right)^4
\qquad (h=h_c).
\end{equation}
Since $B_{k_c}=R_{k_c}=\sqrt3/5>0$, rationalization gives
$\varepsilon_-(k,h_c)=(R_k^2-B_k^2)/(R_k+B_k)$.
Thus, with $q=k-k_c$ and $d=h-h_c$,
\begin{equation}
\label{eq:S9_lowenergy}
\varepsilon_-(k_c+q,h_c+d)
=\frac{3\sqrt3}{10}q^4-\frac{\sqrt3}{2}d
 +\mathcal{O}(q^5,dq,d^2).
\end{equation}
{ Our tuning within the published model gives a linearly detuned $z=4$ edge rather than ordinary DN--PT criticality. With $s=\cos k-1/2$, the exact identity is}
\begin{equation}\label{eq:quartic_off}
R_k^2-B_k^2=\tfrac{16}{25}s^4+2d(s-\tfrac3{10})+d^2.
\end{equation}
{ On the gapless side ($d>0$), setting $q=d^{1/4}y$ in the zero-energy equation gives $cy^4-u+\mathcal{O}(d^{1/4})=0$, with $c=3\sqrt3/10$ and $u=\sqrt3/2$. The simple limiting roots imply}
\begin{equation}\label{eq:quartic_Q}
k_{L,R}=k_c\mp(5/3)^{1/4}d^{1/4}+\mathcal{O}(d^{1/2}),\qquad Q=k_R-k_L\sim2(5/3)^{1/4}d^{1/4}.
\end{equation}
The negative-energy pocket lies between these roots. The spectrum fixes $z=4$ and the inverse soft momentum scale is proportional to $|d|^{-1/4}$; the physical meaning of $Q$ is established below.

\subsection{Incommensurate Correlations and Spatial Scaling}
\label{method:4B}
Use the Green functions and Wick identity of Sec.~\ref{method:1C}, with coherence factors $A_k=(h+\cos k)/R_k$ and $C_k=\gamma\sin k/R_k$. The BCS background is analytic near $h_c$; the pocket removes the anomalous pairing and replaces the even local state by a singly occupied state. In the Fourier convention assigning the occupied odd state to $+k$, integration by parts gives, for fixed $d>0$ and $\ell\to\infty$,
\begin{align}\label{eq:quartic_green}
G(\ell)&=\frac{A_R\sin(k_R\ell)-A_L\sin(k_L\ell)+i[\cos(k_L\ell)-\cos(k_R\ell)]}{2\pi\ell}+\mathcal{O}(\ell^{-2}),\notag\\
\mathcal F(\ell)&=\frac{C_L\cos(k_L\ell)-C_R\cos(k_R\ell)}{2\pi\ell}+\mathcal{O}(\ell^{-2}).
\end{align}
These follow from the pocket corrections in Eq.~\eqref{eq:S3_green_decomposition} with the replaced coherence factors. Substitution into $C_c^{zz}=4(|\mathcal F|^2-|G|^2)$, using $A_i^2+C_i^2=1$ at each endpoint $i=L,R$, gives
\begin{align}\label{eq:quartic_wick}
C_c^{zz}(\ell)&=\frac{-A_L^2-A_R^2+M\cos(Q\ell)+P\cos[(k_R+k_L)\ell]}{\pi^2\ell^2}+\mathcal{O}(\ell^{-3}),\notag\\
M&=1-C_LC_R+A_LA_R,\qquad P=1-C_LC_R-A_LA_R.
\end{align}
The $2k_L$ and $2k_R$ terms cancel individually. At closure $A_c=-\sqrt3/2$, $C_c=1/2$, so $M\to3/2$ and $P\to0$. Writing $A_k+iC_k=e^{i\theta_k}$,
\begin{equation}\label{eq:quartic_shortwave}
P=1-\cos(\theta_R-\theta_L),\qquad \partial_k\theta=\frac{\gamma(1+h\cos k)}{R_k^2},\qquad \partial_k\theta|_c=1.
\end{equation}
{ Thus $P=Q^2[1+o(1)]/2$: the short-wave term is suppressed, rather than exactly canceled as at the quadratic edge.}

To justify the joint critical limit without relying on a nonuniform fixed-field expansion, let $d\to0^+$ and $\ell\to\infty$ at fixed nonzero $Q\ell$. Inside the pocket, replacing the coherence factors by $A_c,C_c$ incurs $\mathcal{O}(Q^2)$ absolute errors in the Green functions. With $k_0=(k_L+k_R)/2$ and $s_\ell=\sin(Q\ell/2)/(\pi\ell)$, the leading terms are $G=s_\ell[A_c\cos(k_0\ell)+i\sin(k_0\ell)]$ and $\mathcal F=s_\ell C_c\sin(k_0\ell)$. Wick contraction yields
\begin{equation}\label{eq:quartic_corr_scaling}
 C_c^{zz}(\ell)=-\frac{3[1-\cos(Q\ell)]}{2\pi^2\ell^2}+\mathcal{O}(Q^3).
\end{equation}
The error is absolute, including at the zeros of the leading term. The dominant opening correlation wavevector is therefore the pocket difference, with $\bar\beta=1/4$ by Eq.~\eqref{eq:quartic_Q}.

\subsection{\texorpdfstring{Storage-Deficit Readout of $\bar{\beta}=1/4$}{Storage-Deficit Readout of beta-bar=1/4}}
\label{method:4C}
{ We apply the double quench of Sec.~\ref{sec:S2A} to $\mathcal H_{\rm ext}$, starting from its Gibbs state at $h_0$, with $\Delta h_{\rm ch}=0.7$ in the normalization of Eq.~\eqref{eq:S9_model}. Using the stage notation of Sec.~\ref{method:2A} with the extended-chain dispersion, $R_k^{(0)}=R_k(h_0)$ and $R_k^{(1)}=R_k(h_0+\Delta h_{\rm ch})$, the mean storage is}
\begin{equation}
\label{eq:S9_storage}
\overline w_{\rm ext}(h_0,T)
=\int_0^\pi\frac{dk}{2\pi}\,K_k^{\rm ext}F_{\beta,k}^{\rm ext}.
\end{equation}
Here $K_k^{\rm ext}=(\Delta h_{\rm ch})^2\gamma^2\sin^2k/(R_k^{(0)}[R_k^{(1)}]^2)$ and $F_{\beta,k}^{\rm ext}=\sinh(\beta R_k^{(0)})/[\cosh(\beta R_k^{(0)})+\cosh(\beta B_k)]$. The even-pair energies are $\pm R_k^{(0)}$, rather than the $\pm2R_p^{(0)}$ normalization of the Ising--DM chain; odd states are inert. With the overall factor $1/2$ in Eq.~\eqref{eq:S9_model}, the magnetization identity of Sec.~\ref{method:2A} becomes $W_{\rm ext}(t)=(\Delta h_{\rm ch}/2)[\langle M_z(t)\rangle-\langle M_z(0)\rangle]$. For this pulse, $K_{k_c}^{\rm ext}=147/(380\sqrt3)>0$ and $[\partial_{h_0}\overline w_{\rm reg}]_{h_c}\simeq0.00906461>0$, allowing the soft occupation to compete with the regular background.

At zero temperature the population difference is $\Theta(R_k^{(0)}-|B_k|)$. Switching off $D$ and $F$ at fixed $h_0,\gamma,\Delta h_{\rm ch}$ leaves $K_k^{\rm ext}$ unchanged. The mean deficit is thus
\begin{equation}\label{eq:quartic_spatial_readout}
\Delta\overline w=\int_{k_L}^{k_R}\frac{dk}{2\pi}K_k^{\rm ext}
=\frac{147}{380\sqrt3\pi}(5/3)^{1/4}d^{1/4}[1+o(1)],\quad d=h_0-h_c>0.
\end{equation}
Because the reference is analytic, $\overline w(h_c,0)-\overline w(h_c+d,0)$ has the same leading term. The mean-deficit readout therefore yields $\bar\beta=1/4$ without using the spectral exponent as input.

Independent lattice checks solve Eq.~\eqref{eq:quartic_off} after setting $s=d^{1/4}y$ and dividing by $d$, using bracketed Brent roots and adaptive integration. Pocket integration and direct reference subtraction agree within $4.4\times10^{-17}$ in the reported fit data. At $d=10^{-12}$, $\Delta\overline w/d^{1/4}=0.0807768576$ approaches the analytic prefactor $0.08077657328$. At $d=10^{-6}$, independent full Green-function integrals give absolute differences from Eq.~\eqref{eq:quartic_wick} in $\pi^2\ell^2 C_c^{zz}$ of $3.24\times10^{-4}$, $1.87\times10^{-5}$, and $3.36\times10^{-6}$ at $\ell=219,744,2843$. Table~\ref{tab:spatial} reports free-slope fits on 81 logarithmic samples per window. The other two spatial readouts have not been independently tested for this quartic model.

\begin{table}[!htbp]
\caption{{Quartic-edge spatial scaling: log--log slopes of $Q$ and $\Delta\overline w$ from 81 detunings per window, approaching $1/4$.}}\label{tab:spatial}
\centering\begin{minipage}{0.80\linewidth}\centering
\begin{tabular*}{\linewidth}{@{\extracolsep{\fill}}ccc}\toprule
Detuning interval & Slope of $\ln Q$ & Slope of $\ln\Delta\overline w$\\
\midrule
$10^{-6}$--$10^{-3}$ & 0.248289 & 0.263578\\
$10^{-8}$--$10^{-4}$ & 0.249629 & 0.252946\\
$10^{-10}$--$10^{-6}$ & 0.249963 & 0.250292\\
$10^{-12}$--$10^{-8}$ & 0.249996 & 0.250029\\
Asymptotic theory & 0.250000 & 0.250000\\
\bottomrule\end{tabular*}\end{minipage}
\end{table}

\subsection{\texorpdfstring{Thermal and Finite-Size Readout of $z=4$}{Thermal and Finite-Size Readout of z=4}}
\label{method:4D}\label{subsec:S9B}
\subsubsection*{{Thermal Scaling and Leading Corrections}}
With $\Delta h=h_c-h_0>0$ on the gapped side, $c=3\sqrt3/10$ and $u=\sqrt3/2$, Eq.~\eqref{eq:general_polylog} gives the critical $T^{1/4}$ deficit and the collapse tested in Fig.~3. The exact thermal reference switches off $B_k$ without changing the paired spectrum.

\begin{figure}[!htbp]
\centering
\hypertarget{smfig:S9}{}
\SMFigureGraphic[0.50\linewidth]{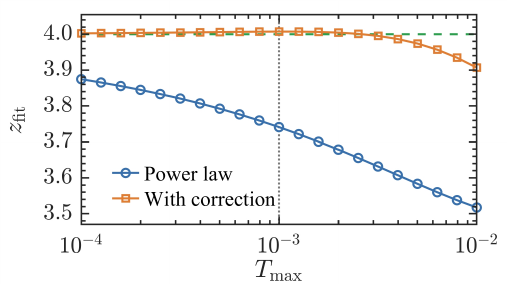}
\caption{{Fit-window stability of the critical-field storage readout at the quartic edge. The lower cutoff is $T_{\min}=10^{-6}$; each fit uses 81 logarithmic temperatures up to $T_{\max}$. Circles: pure power laws; squares: fits with the leading correction. Dashed and dotted lines: $z=4$ and the main-text cutoff, respectively.}}
\label{fig:S9}
\end{figure}

{ The leading correction from Sec.~\ref{method:3A} is proportional to $T^{1/2}$, slower than the quadratic-edge correction. Using the same sampling and quadrature, fits over $10^{-6}\le T\le10^{-3}$ give $1/z_{\rm fit}\simeq0.249542$ ($z_{\rm fit}\simeq4.0073$) with the leading correction and $z_{\rm fit}\simeq3.7404$ for a pure power law. In \SMFigureRef{S9}, the corrected exponent remains near four until higher-order corrections become appreciable ($z_{\rm fit}\simeq3.9067$ at $T_{\max}=10^{-2}$). The common window in main-text Fig.~3(a) retains the leading-correction regime without enforcing an integer exponent.

The collapse in main-text Fig.~3(b) uses the $x$ grid and normalization of Sec.~\ref{method:3A}, with $T=(10^{-6},10^{-5},10^{-4})$. The largest relative deviation is $7.2\%$ at the highest temperature and decreases on cooling. The critical-field and collapse data agree between 128- and 256-point quadrature to relative accuracy $3\times10^{-15}$.}

\FloatBarrier

\subsubsection*{{Thermal and Finite-Size Peak Drifts}}
{Equation~\eqref{eq:general_peak} gives $u\beta\Delta h_\beta=\tfrac34\ln\beta+B_4+o(1)$, where}
\begin{equation}\label{eq:S9_green_curve}
 B_4=\ln(uC_4/s_4)\simeq1.981156,\qquad
 \Delta h_\beta\simeq\frac{\tfrac32\ln\beta+2B_4}{\sqrt3\,\beta}.
\end{equation}
Here $C_4=K_{k_c}^{\rm ext}\Gamma(1/4)/(4\pi c^{1/4})$ and $s_4=[\partial_{h_0}\overline w_{\rm reg}]_{h_c}\simeq0.00906461$ are evaluated independently of the peak fit. For $N=24m$, the fixed antiperiodic fermionic grid $k_j=(2j+1)\pi/N$ has offset $a=1/2$ at $k_c=\pi/3$. Its discrete mean is the sum of $K_k^{\rm ext}F_{\beta,k}^{\rm ext}/N$ over positive momenta, without an additional total-parity projection. The nonresonant shell factor is
\begin{equation}\label{eq:S9_quartic_shell}
\mathcal S_4(\alpha)=\sum_{\ell\in\mathbb Z}\exp[-c(2\pi)^4\alpha(\ell+\tfrac12)^4],\qquad \alpha=\beta/N^4.
\end{equation}
Application of Eq.~\eqref{eq:general_finite} with $u_N=u$ gives $A_\infty=\sqrt3/2$, $A_N=2\sqrt3$, and $A_N/A_\infty=4$.

{ \par\noindent\textbf{Independent temperature-optimization check.} Maximizing $\alpha\mathcal S_4(\alpha)$ gives $\alpha_*^{(4)}\simeq0.0197569$. An independent full-lattice check solves the storage stationarity condition at fixed $N,\beta$ and maximizes $Y_N$ over $\beta$ (96 logarithmically spaced trial inverse temperatures in $[2\times10^5,3\times10^{12}]$, followed by bounded refinement in $\ln\beta$). No $N^4$ dependence is imposed. For $N=480,960,1920,2688$, the resulting $\beta_*/N^4$ values are $0.0197498$, $0.0197548$, $0.0197563$, and $0.0197566$, respectively. The last differs from the shell prediction by approximately $1.6\times10^{-5}$ in relative terms (Table~\ref{tab:slopes}), independently confirming the selection of the $\beta\sim N^4$ scaling window.}

\begin{figure}[!htbp]
\centering
\hypertarget{smfig:S10}{}
\SMFigureGraphic[0.48\linewidth]{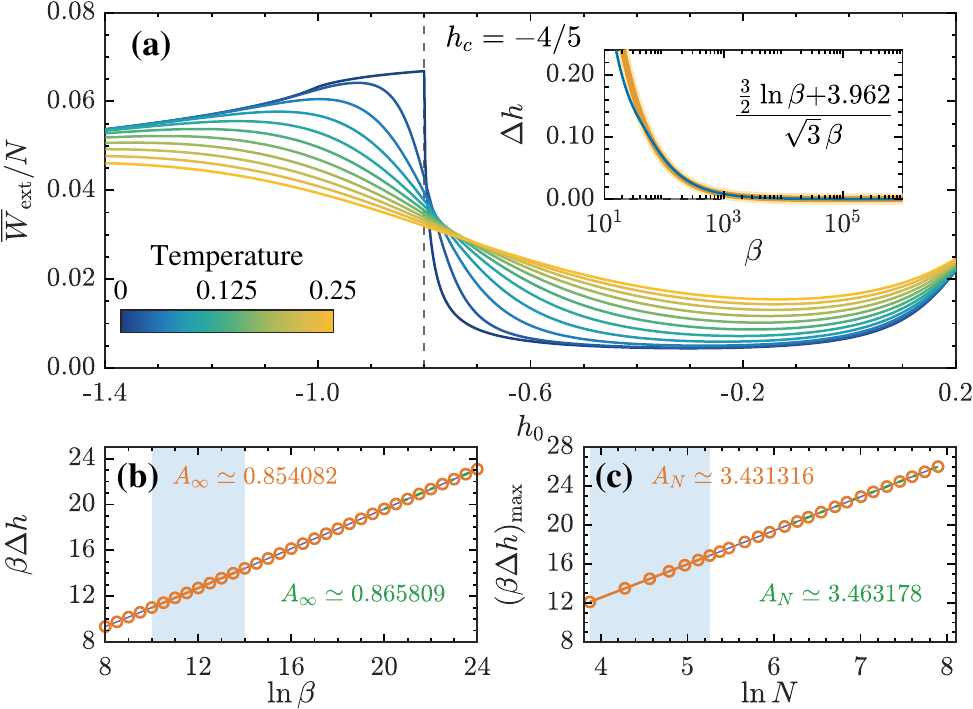}
\caption{{ Quartic-edge benchmark ($z=4$) at $(D,F,\gamma,h_c)=(2/5,4/5,1/5,-4/5)$, $k_c=\pi/3$, and $\Delta h_{\mathrm{ch}}=0.7$. (a) $\overline W_{\mathrm{ext}}/N$ at $T=0,0.025,\ldots,0.25$; inset: peak shift $h_c-h_p$ and Eq.~\eqref{eq:S9_green_curve}. (b) $Y_\infty=\beta(h_c-h_p)$ over $8\le\ln\beta\le24$. (c) $Y_{N,\max}=\max_\beta[\beta(h_c-h_p)]$ for $N=24m$ ($48\le N\le2688$), with fixed APBC fermions. Orange lines/shading: main-text fits; green dashes: asymptotic fits (Table~\ref{tab:slopes}).}}
\label{fig:S10}
\end{figure}

{ In \SMFigureRef{S10}, panels (b) and (c) follow the same order as main-text Fig.~4. The thermodynamic scan uses 321 equally spaced points over $8\le\ln\beta\le24$; the main-text fit uses 81 points over $10\le\ln\beta\le14$. The finite-size scan includes 111 sizes $N=48,72,\ldots,2688$; the main-text fit uses the first seven ($48\le N\le192$). For these seven sizes, 72 trial inverse temperatures over $4\le\ln\beta\le25$ are followed by bounded refinement, and a 144-point search changes $Y_{N,\max}$ by less than $10^{-12}$. The gapped-side stationarity root is unique on $0\le Y_N\le80$ and has negative curvature at $\beta_*$ and at $0.8\beta_*,1.2\beta_*$. The main-text optimal temperatures are $3.73\times10^{-8}\lesssim T_*\lesssim9.69\times10^{-6}$. The larger sizes use 60 trial temperatures with the upper bound $\ln\beta=32$. No temperature--size power law is imposed. For the continuum peak positions, 128- and 256-point segmented Gauss--Legendre rules agree to within $3\times10^{-14}$ in $Y_\infty$ at the endpoints and midpoint of the fit window.

The elevated-temperature slopes $A_\infty\simeq0.854082$ and $A_N\simeq3.431316$ give $z_{\rm QB}\simeq4.0176$. Fits over $20\le\ln\beta\le24$ and $480\le N\le2688$ yield $A_\infty\simeq0.865809$, $A_N\simeq3.463178$, and $z_{\rm QB}\simeq3.9999$. }

\FloatBarrier
\subsubsection*{{Numerical Stability and Comparison of Both Edges}}
{ Table~\ref{tab:slopes} compares both windows. While finite-window corrections can partially cancel in the slope ratio, the independent convergence of slopes and temperature optima validates the asymptotic relation.}

\begin{table}[!h]
\caption{{Peak-drift slopes for the elevated-temperature and asymptotic windows, and optimal-temperature coefficients. Differences are finite-window effects, not statistical error bars.}}\label{tab:slopes}
\centering\begin{minipage}{0.88\linewidth}\centering
\begin{tabular*}{\linewidth}{@{\extracolsep{\fill}}lcc}\toprule
Quantity & Quadratic edge & Quartic edge\\\midrule
$A_\infty$ (theory) & $1/(2\sqrt2)$ & $\sqrt3/2$\\
$A_N$ (theory) & $1/\sqrt2$ & $2\sqrt3$\\
\midrule
\multicolumn{3}{l}{{\textit{Elevated-temperature fits (main text)}}}\\
$A_\infty$ & 0.356205 & 0.854082\\
$A_N$ & 0.718215 & 3.431316\\
$A_N/A_\infty$ & 2.0163 & 4.0176\\
$N$ fit range & 82--250 & 48--192\\
$\ln\beta$ fit range & 8--12 & 10--14\\
\midrule
\multicolumn{3}{l}{{\textit{Asymptotic-window checks}}}\\
$A_\infty$ & 0.353565 & 0.865809\\
$A_N$ & 0.707581 & 3.463178\\
$A_N/A_\infty$ & 2.0013 & 3.9999\\
$N$ fit range & 898--17362 & 480--2688\\
$\ln\beta$ fit range & 18--24 & 20--24\\
\midrule
$\alpha_*$ (shell theory) & {$0.4041764$} & {$0.0197569$}\\
$\beta_*/N^z$ (check) & {$0.4041764$ (limit; \SMFigurePanelRef{S8}{b})} & {$0.0197566$} ($N=2688$)\\
\bottomrule\end{tabular*}\end{minipage}
\end{table}
\FloatBarrier

{ \par\noindent\textbf{Numerical stability at ultralow temperatures.} Independent checks rationalize the soft energies using the identity preceding Eq.~\eqref{eq:S1_low_energy} for the quadratic edge and Eq.~\eqref{eq:quartic_off} divided by $R_k+B_k$ for the quartic edge. We retain the signed detuning ($\Delta h=Y/\beta$ on the gapped side), evaluate $\cos(k_c+q)-\cos k_c=-2\sin(k_c+q/2)\sin(q/2)$, and use Fermi factors to avoid overflow. With the analytic field derivative of the full-lattice storage, segmented 128- and 256-point Gauss--Legendre rules agree within $2\times10^{-12}$ in $Y_\infty$ at $\ln\beta=20,22,24$ for both edges. At $\ln\beta=24$, a 50-digit evaluation of the direct spectrum and stationarity residual confirms $Y_\infty\simeq8.7724388948$ ($z=2$) and $23.0724566962$ ($z=4$). At $N=2688$, $\beta_*\simeq1.031404\times10^{12}$, the 50-digit quartic finite sum gives $Y_N\simeq26.0028692553$. All three results agree with rationalized double precision within $5\times10^{-12}$, testing cancellation errors separately from quadrature convergence.}

\FloatBarrier

For a linearly detuned isolated edge, $Q\sim2(-u\Delta h/c)^{1/z}$, so $\bar\beta z=1$ if the difference-momentum contribution to the physical correlation retains nonzero amplitude. This is not a general exponent identity: $\varepsilon(q)\simeq cq^4-u d q^2$, for example, has $z=4$ at $d=0$ but outer zero separation proportional to $d^{1/2}$. { The spatial and dynamical readouts therefore remain independent, without assuming the exponent relation $\bar\beta=1/z$. The asymmetric point (Sec.~\ref{method:1D}) lies outside the isolated-edge assumptions.}

\clearpage
\section*{References}
\phantomsection\label{sm:references}
\begin{SMbibliography}{17}
\bibitem{SMLieb1961}
E. Lieb, T. Schultz, and D. Mattis,
Two soluble models of an antiferromagnetic chain,
\href{https://doi.org/10.1016/0003-4916(61)90115-4}
{Ann. Phys. (N.Y.) \textbf{16}, 407--466 (1961).}

\bibitem{SMDzhaparidze1978}
G. I. Dzhaparidze and A. A. Nersesyan,
Magnetic-field phase transition in a one-dimensional
system of electrons with attraction,
\href{http://jetpletters.ru/ps/1549/article_23715.shtml}
{JETP Lett. \textbf{27}, 334 (1978).}

\bibitem{SMPokrovsky1979}
V. L. Pokrovsky and A. L. Talapov,
Ground state, spectrum, and phase diagram of
two-dimensional incommensurate crystals,
\href{https://doi.org/10.1103/PhysRevLett.42.65}
{Phys. Rev. Lett. \textbf{42}, 65 (1979).}

\bibitem{SMAntal1997}
T. Antal, Z. R\'acz, and L. Sasv\'ari,
Nonequilibrium steady state in a quantum system:
One-dimensional transverse Ising model with energy current,
\href{https://doi.org/10.1103/PhysRevLett.78.167}
{Phys. Rev. Lett. \textbf{78}, 167 (1997).}

\bibitem{SMLuo2022}
Q. Luo,
Analytical results for the unusual Gr\"uneisen ratio
in the quantum Ising model with
Dzyaloshinskii-Moriya interaction,
\href{https://doi.org/10.1103/PhysRevB.105.L060401}
{Phys. Rev. B \textbf{105}, L060401 (2022).}

\bibitem{SMZhu2003}
L. Zhu, M. Garst, A. Rosch, and Q. Si,
Universally diverging Gr\"uneisen parameter and the
magnetocaloric effect close to quantum critical points,
\href{https://doi.org/10.1103/PhysRevLett.91.066404}
{Phys. Rev. Lett. \textbf{91}, 066404 (2003).}

\bibitem{SMGarst2005}
M. Garst and A. Rosch,
Sign change of the Gr\"uneisen parameter and
magnetocaloric effect near quantum critical points,
\href{https://doi.org/10.1103/PhysRevB.72.205129}
{Phys. Rev. B \textbf{72}, 205129 (2005).}

\bibitem{SMZhang2019}
L. Zhang,
Universal thermodynamic signature of self-dual quantum critical points,
\href{https://doi.org/10.1103/PhysRevLett.123.230601}
{Phys. Rev. Lett. \textbf{123}, 230601 (2019).}

\bibitem{SMDing2021}
L.-J. Ding and Y. Zhong,
Gr\"uneisen ratio quest for self-duality of quantum criticality
in a spin-$1/2$ XY chain with Dzyaloshinskii--Moriya interaction,
\href{https://doi.org/10.1088/1572-9494/ac061d}
{Commun. Theor. Phys. \textbf{73}, 095701 (2021).}

\bibitem{SMBarouch1971}
E. Barouch and B. M. McCoy,
Statistical mechanics of the XY model. II. Spin-correlation functions,
\href{https://doi.org/10.1103/PhysRevA.3.786}
{Phys. Rev. A \textbf{3}, 786--804 (1971).}

\bibitem{SMGrazi2024}
R. Grazi, D. Sacco Shaikh, M. Sassetti,
N. Traverso Ziani, and D. Ferraro,
Controlling energy storage crossing quantum phase
transitions in an integrable spin quantum battery,
\href{https://doi.org/10.1103/PhysRevLett.133.197001}
{Phys. Rev. Lett. \textbf{133}, 197001 (2024).}

\bibitem{SMPfeuty1970}
P. Pfeuty,
The one-dimensional Ising model with a transverse field,
\href{https://doi.org/10.1016/0003-4916(70)90270-8}
{Ann. Phys. (N.Y.) \textbf{57}, 79--90 (1970).}

\bibitem{SMLuo2018}
Q. Luo, J. Zhao, and X. Wang,
Fidelity susceptibility of the anisotropic $XY$ model: The exact solution,
\href{https://doi.org/10.1103/PhysRevE.98.022106}
{Phys. Rev. E \textbf{98}, 022106 (2018).}

\bibitem{SMWang2018}
Q. Wang, D. Cao, and H. T. Quan,
Effects of the Dzyaloshinsky-Moriya interaction on nonequilibrium thermodynamics in the XY chain in a transverse field,
\href{https://doi.org/10.1103/PhysRevE.98.022107}
{Phys. Rev. E \textbf{98}, 022107 (2018).}

\bibitem{SMGottlieb1999}
D. Gottlieb and J. R\"ossler,
Exact solution of a spin chain with binary and ternary interactions of Dzialoshinsky-Moriya type,
\href{https://doi.org/10.1103/PhysRevB.60.9232}
{Phys. Rev. B \textbf{60}, 9232 (1999).}

\bibitem{SMKrokhmalskii2008}
T. Krokhmalskii, O. Derzhko, J. Stolze, and T. Verkholyak,
Dynamic properties of the spin-$1/2$ XY chain with three-site interactions,
\href{https://doi.org/10.1103/PhysRevB.77.174404}
{Phys. Rev. B \textbf{77}, 174404 (2008).}

\bibitem{SMCao2024}
K. Cao, Y. Hu, P. Tong, and G. Yang,
Dynamical relaxation behavior of an extended XY chain with a gapless phase following a quantum quench,
\href{https://doi.org/10.1103/PhysRevB.109.024303}
{Phys. Rev. B \textbf{109}, 024303 (2024).}
\end{SMbibliography}

\end{document}